\pdfoutput=1
\documentclass[12pt,a4paper]{article}
\usepackage[T1]{fontenc}
\usepackage[utf8]{inputenc}
\usepackage{lmodern}
\usepackage{textcomp}
\usepackage{amsmath,amssymb}
\usepackage[margin=25mm]{geometry}
\usepackage{setspace}
\usepackage{graphicx}
\usepackage{float}
\usepackage{longtable,booktabs,array,calc}
\usepackage[font={small,stretch=1.0},labelformat=empty]{caption}
\usepackage{microtype}
\usepackage{xurl}
\usepackage[hidelinks]{hyperref}
\usepackage{newunicodechar}
\makeatletter % room for a table's caption and first rows; no reward for a page break (a reward leaves half-empty pages)
\newcommand{\roomfor}[1]{\par\penalty0\begingroup\setlength{\dimen@}{#1}\dimen@ii\pagegoal\advance\dimen@ii-\pagetotal\ifdim\dimen@>\dimen@ii\ifdim\dimen@ii>\z@\vfil\fi\break\fi\endgroup}
\makeatother

\providecommand{\tightlist}{\setlength{\itemsep}{0pt}\setlength{\parskip}{0pt}}
\newunicodechar{α}{\ensuremath{\alpha}}
\newunicodechar{β}{\ensuremath{\beta}}
\newunicodechar{γ}{\ensuremath{\gamma}}
\newunicodechar{δ}{\ensuremath{\delta}}
\newunicodechar{ε}{\ensuremath{\varepsilon}}
\newunicodechar{ζ}{\ensuremath{\zeta}}
\newunicodechar{η}{\ensuremath{\eta}}
\newunicodechar{θ}{\ensuremath{\theta}}
\newunicodechar{κ}{\ensuremath{\kappa}}
\newunicodechar{λ}{\ensuremath{\lambda}}
\newunicodechar{μ}{\ensuremath{\mu}}
\newunicodechar{ν}{\ensuremath{\nu}}
\newunicodechar{ξ}{\ensuremath{\xi}}
\newunicodechar{π}{\ensuremath{\pi}}
\newunicodechar{ρ}{\ensuremath{\rho}}
\newunicodechar{σ}{\ensuremath{\sigma}}
\newunicodechar{τ}{\ensuremath{\tau}}
\newunicodechar{φ}{\ensuremath{\varphi}}
\newunicodechar{χ}{\ensuremath{\chi}}
\newunicodechar{ψ}{\ensuremath{\psi}}
\newunicodechar{ω}{\ensuremath{\omega}}
\newunicodechar{Γ}{\ensuremath{\Gamma}}
\newunicodechar{Δ}{\ensuremath{\Delta}}
\newunicodechar{Λ}{\ensuremath{\Lambda}}
\newunicodechar{Σ}{\ensuremath{\sum}}
\newunicodechar{Φ}{\ensuremath{\Phi}}
\newunicodechar{Ψ}{\ensuremath{\Psi}}
\newunicodechar{Ω}{\ensuremath{\Omega}}
\newunicodechar{−}{\ensuremath{-}}
\newunicodechar{×}{\ensuremath{\times}}
\newunicodechar{·}{\ensuremath{\cdot}}
\newunicodechar{≤}{\ensuremath{\le}}
\newunicodechar{≥}{\ensuremath{\ge}}
\newunicodechar{≈}{\ensuremath{\approx}}
\newunicodechar{≠}{\ensuremath{\neq}}
\newunicodechar{∈}{\ensuremath{\in}}
\newunicodechar{→}{\ensuremath{\to}}
\newunicodechar{∅}{\ensuremath{\emptyset}}
\newunicodechar{½}{\ensuremath{\tfrac{1}{2}}}
\newunicodechar{√}{\ensuremath{\surd}}
\newunicodechar{⊗}{\ensuremath{\otimes}}
\newunicodechar{⟨}{\ensuremath{\langle}}
\newunicodechar{⟩}{\ensuremath{\rangle}}
\newunicodechar{∎}{\ensuremath{\blacksquare}}
\newunicodechar{∼}{\ensuremath{\sim}}
\newunicodechar{′}{\ensuremath{'}}
\newunicodechar{∇}{\ensuremath{\nabla}}
\newunicodechar{ᵢ}{\ensuremath{_{i}}}
\newunicodechar{ⱼ}{\ensuremath{_{j}}}
\newunicodechar{ₖ}{\ensuremath{_{k}}}
\newunicodechar{ₛ}{\ensuremath{_{s}}}
\newunicodechar{ₙ}{\ensuremath{_{n}}}
\newunicodechar{ₓ}{\ensuremath{_{x}}}
\newunicodechar{ᵧ}{\ensuremath{_{y}}}
\newunicodechar{ₗ}{\ensuremath{_{l}}}
\newunicodechar{₀}{\ensuremath{_{0}}}
\newunicodechar{₁}{\ensuremath{_{1}}}
\newunicodechar{₂}{\ensuremath{_{2}}}
\newunicodechar{₃}{\ensuremath{_{3}}}
\newunicodechar{₄}{\ensuremath{_{4}}}
\newunicodechar{₅}{\ensuremath{_{5}}}
\newunicodechar{₆}{\ensuremath{_{6}}}
\newunicodechar{₇}{\ensuremath{_{7}}}
\newunicodechar{₈}{\ensuremath{_{8}}}
\newunicodechar{₉}{\ensuremath{_{9}}}
\newunicodechar{⁰}{\ensuremath{^{0}}}
\newunicodechar{¹}{\ensuremath{^{1}}}
\newunicodechar{²}{\ensuremath{^{2}}}
\newunicodechar{³}{\ensuremath{^{3}}}
\newunicodechar{⁴}{\ensuremath{^{4}}}
\newunicodechar{⁵}{\ensuremath{^{5}}}
\newunicodechar{⁶}{\ensuremath{^{6}}}
\newunicodechar{⁷}{\ensuremath{^{7}}}
\newunicodechar{⁸}{\ensuremath{^{8}}}
\newunicodechar{⁹}{\ensuremath{^{9}}}
\newunicodechar{⁻}{\ensuremath{^{-}}}
\newunicodechar{⁽}{\ensuremath{^{(}}}
\newunicodechar{⁾}{\ensuremath{^{)}}}
\newunicodechar{ⁿ}{\ensuremath{^{n}}}
\newunicodechar{ᵏ}{\ensuremath{^{k}}}
\newunicodechar{ʳ}{\ensuremath{^{r}}}
\newunicodechar{ᵈ}{\ensuremath{^{d}}}
\newunicodechar{ᵀ}{\ensuremath{^{\mathsf{T}}}}

\begin{document}
\begin{center}
{\Large\bfseries Hypergraph-phase quantum kernels with 3-body terms: a measured concentration window, a closed-form surrogate and a pre-specified benchmark on simulated mammograms\par}
\vspace{1.2em}
{\large Achraf Toufah, Mohamed Achraf Kadim and Moulay Youssef El Hafidi$^{*}$\par}
\vspace{0.6em}
{\small Qanary Inc., Dover, Delaware, United States\\
$^{*}$Corresponding author: Moulay Youssef El Hafidi, \href{mailto:myelhafidi@qanary.net}{myelhafidi@qanary.net}\par}
\end{center}
\vspace{0.6em}
{\small\setstretch{1.0}
\noindent\textbf{ORCID:} A. Toufah 0009-0006-6802-3905; M. A. Kadim 0009-0009-0103-8223; M. Y. El Hafidi 0000-0001-7413-3293\par\smallskip
\noindent\textbf{Running title:} Concentration window for 3-body quantum kernels\par\smallskip
\par}
\begin{abstract}
Hypergraph phase maps extend the pairwise ZZ feature map with higher-order interaction terms and give quantum kernels access to phase structure that no pairwise map can represent. Richer phase structure also drives fidelity kernels towards exponential concentration, so the operating window has to be known. We define a family of fidelity kernels with singleton, pairwise and 3-body phase terms, prove that members with pairwise terms are non-stationary, that 3-body terms carry irreducible phase content and that the mean kernel never falls below \(2^{-n}\) at any bandwidth or repetition count, and derive closed-form surrogates that match the kernel to second order in the bandwidth at one and two repetitions. The metric of the surrogate gives a bandwidth in closed form from the circuit and the covariance of the inputs, without labels or kernel evaluations. In exact classical statevector simulation of 48 combinations of circuit, inputs and qubit count, it locates the lower edge of the window to within 27\% and the surrogate its upper edge to within a factor of two, over bandwidths that differ by a factor of 213. In three tests with criteria fixed in advance, on 32 classification tasks, no single multiple of it suits every task, but a multiple tuned on one circuit carries over to another at a mean cost of 0.001 in AUC, against 0.015 when the bandwidth itself is carried over. In a pre-specified benchmark on 1,200 simulated mammography patches (M-SYNTH), the member with all pairs and all triples was run at \(\beta = 2\pi\), the operating point of an earlier pairwise benchmark and 122 times the upper edge of its window: no concentration criterion was met from 8 to 20 qubits, and at 8 qubits the test AUC was at chance, 0.488 against 0.934 for the best classical learner (non-confirmatory). Bandwidth has to shrink as hyperedge order grows, by a factor that the metric supplies.
\end{abstract}
\clearpage
\hypertarget{introduction}{%
\section{1. Introduction}\label{introduction}}

Quantum kernel methods embed classical data in quantum states and learn with the fidelity between embedded states as the kernel {[}1,2{]}. The feature map fixes the inductive bias of the resulting model {[}3{]}. The ZZ feature map, with pairwise phase terms on an entangling graph, is a common reference construction {[}1{]}. Hypergraph phase maps generalise it with phase terms on hyperedges of order three and above, which add to the phase function terms on products of three input coordinates that no pairwise phase function contains (Proposition 3).

Expressive feature maps carry a known cost. As the phase structure becomes richer, kernel values between distinct inputs concentrate towards the floor \(2^{-n}\) set by the Hilbert-space dimension, and the Gram matrix approaches the identity {[}4{]}. The bandwidth, the scale applied to the inputs before encoding, controls this effect and governs generalisation {[}5,6{]}. The trade-off has been characterised for product maps and for maps with pairwise terms {[}5--7{]}. This paper measures where the informative operating window lies for maps with 3-body terms, how it moves with qubit count, bandwidth and hyperedge order, and shows that the metric of the circuit gives its position in closed form.

Measuring the window also requires strong comparators. The framework for quantum advantage proposed by Lanes et al.~{[}8{]}, a preprint, asks that a claimed advantage be validated and exceed what classical computation attains, and the power-of-data analysis of Huang et al.~compares quantum kernels with classical learners trained on the same data {[}9{]}. At small bandwidth a fidelity kernel is close to a Gaussian kernel weighted by the quantum Fisher information metric of the circuit {[}10{]}, and for the ZZ map that metric has a closed signless-Laplacian form {[}11{]}. We extend that surrogate to 3-body terms and use it, with learned surrogates and six classical learners, as the comparator set. The study builds on our earlier work on quantum feature maps for lung-cancer classification {[}12{]} and on quantum-kernel benchmarks on breast imaging data, including the simulated mammograms used here {[}13{]}.

\hypertarget{related-work}{%
\subsection{1.1 Related work}\label{related-work}}

\textbf{Quantum kernel methods.} Kernel methods fit a linear model in the feature space of a positive-semidefinite kernel; the support-vector machine maximises a soft margin {[}14,15{]}. Quantum kernel methods take the overlap of data-encoding states as the kernel {[}1,2{]}. Havlíček et al.~defined the encoding as a diagonal phase gate over subsets of qubits of any size between Hadamard layers and used subsets of at most two qubits {[}1{]}; coefficient functions for such maps have been compared {[}16,17{]}. Generalisation depends on the inductive bias: the purity of the data-averaged state bounds the largest eigenvalue of the kernel {[}3{]}, and a geometric test on the training data indicates when a quantum kernel may offer a prediction advantage over classical learners {[}9{]}. A separation has been proved for a map built on the discrete logarithm {[}18{]}, covariant kernels have been run on 27 qubits for group-structured data {[}19{]}, embedding kernels can realise any kernel {[}20{]}, and some tasks favour models beyond kernels {[}21{]}. Shot and device noise degrade quantum kernels {[}22{]}, and dissipation can regularise them {[}23{]}. The kernels studied here are Havlíček-type maps with subsets of up to three qubits.

\textbf{Concentration and trainability.} Gradients of random circuits that approximate 2-designs vanish exponentially with the number of qubits {[}24{]}. These barren plateaus arise from global costs {[}25{]}, expressibility {[}26{]} and noise {[}27{]}, are equivalent to cost concentration {[}28{]} and follow from the dynamical Lie algebra for deep circuits {[}29--31{]}. Fidelity kernels concentrate towards \(2^{-n}\) through expressivity, global measurement, entanglement and noise, and estimates from polynomially many shots then carry no information about the inputs {[}4{]}. This concentration is equivalent to barren plateaus {[}32{]}, and projected and quantum Fisher kernels have been proposed against it {[}9,33{]}. The structure of models that provably avoid barren plateaus {[}34{]} and the relation between trainability and dequantisation {[}35{]} have been analysed. These are scaling statements; this paper measures where concentration sets in for fixed maps, and Proposition 5 ties the mean-kernel floor to the binary span of the hyperedges.

\textbf{Bandwidth and spectra.} Bandwidth moves a quantum kernel between underfitting and overfitting and slows the decay of kernel values with qubit count {[}5{]}; it sets the spectrum and the task-model alignment {[}6{]}, which govern generalisation in kernel regression {[}36{]}. For a product kernel, holding the mean kernel fixed needs a bandwidth falling at least as \(n^{-1/2}\), and for an IQP kernel the bandwidth that held the top eigenvalue fixed fell as \(n^{-0.506}\) {[}6{]}. Tuned kernels resemble Gaussian and low-order polynomial kernels {[}7,37{]}; in large benchmarks the feature-scaling range was the most important hyperparameter for classification {[}38{]} and an untuned bandwidth the main cause of poor accuracy {[}39{]}. The bandwidth analyses of {[}5{]}, {[}6{]} and {[}7{]} used unshifted pair terms \(x_{j}x_{k}\), for which the leading small-bandwidth metric is the identity {[}11{]}. Spectral flatness is measured by the effective rank {[}40{]}, capacity by the effective dimension {[}41{]}. In the shifted convention used here, pairs and triples enter at first order; Proposition 6 gives the lower edge of the window through the trace of the metric, reducing to \(n^{-1/2}\) for the product-state member.

\textbf{Diagonal circuits, hypergraph states and Fourier analysis.} Circuits \(H D H\) with \(D\) diagonal are IQP circuits, described through binary codes and matroids {[}42{]}. Efficient classical sampling from them up to multiplicative error would collapse the polynomial hierarchy {[}43{]}, approximate sampling is conjectured hard with degree-3 phase polynomials as one route {[}44{]}, and such polynomials correspond to circuits of \(H\), \(Z\), CZ and CCZ gates {[}45{]}. Controlled-Z gates on the hyperedges of a hypergraph applied to \(|+\rangle \otimes^{n}\) give hypergraph states {[}46,47{]}, and arbitrary real phases give locally maximally entanglable states {[}48{]}, the form of the encoded state at \(r = 1\). Data encodings produce partial Fourier series whose frequencies are fixed by the encoding gates {[}49,50{]}; the encoding enters generalisation bounds {[}51{]}, and frequency redundancy can make coefficients vanish with the qubit count {[}52{]}. On \(\{-1, +1\}^{n}\) the parity characters form an orthonormal basis and the Fourier--Walsh expansion is unique {[}53{]}. Proposition 3 applies this uniqueness to the phase function, and Proposition 5 uses the same binary structure.

\textbf{Classical surrogates and stationarity.} Quantum-inspired classical algorithms with comparable data access have been developed for some quantum algorithms {[}54{]}; quantum models have been approximated by classical surrogates {[}55{]}, tensor networks {[}56{]} and random Fourier features {[}57{]}. Random Fourier features approximate stationary kernels through Bochner's theorem {[}58,59{]}; models with Pauli-rotation encodings are shift-invariant kernel methods {[}57{]}, and the conditions under which such features approximate them efficiently have been characterised {[}60{]}. At small input scaling a fidelity kernel is a Gaussian kernel weighted by the quantum Fisher information metric of the circuit {[}10{]}; for the one-layer ZZ map the metric is \(I + \pi^{2}Q_{2}\), with \(Q_{2}\) the signless Laplacian of the entanglement graph, and at any depth it is the pullback of the Fubini--Study metric {[}11{]}, a preprint. This paper evaluates the metric in closed form with 3-body terms and at two repetitions, and Propositions 1 and 2 show that the kernel is not stationary and bound from below the error of every stationary approximation, the class that random Fourier features approximate.

\textbf{Estimating kernel entries on devices.} On hardware each kernel entry is a probability estimated from finite shots. The shot cost of training a QSVM is known {[}61{]}, finite-sampling bounds and a depolarising-noise model, which contracts the Gram matrix towards \(2^{-n}\), have been given for embedding kernels {[}62{]}, and concentrated kernels need exponentially many shots {[}4{]}. Readout errors are mitigated by inverting the measured noise map {[}63{]}, at an overhead that grows with noise strength and qubit count {[}64{]}; zero-noise extrapolation applies Richardson's method to amplified noise {[}65,66{]}, scaled digitally by unitary folding {[}67{]}, at a sampling cost set by the extrapolation coefficients {[}68{]}. Section 2.4 combines these elements for one kernel entry and uses the SVM dual {[}14{]} to show that a common contraction of the Gram matrix leaves the classifier unchanged once \(C\) is rescaled; the budgets concern a future hardware run, since all kernels here are computed exactly.

\textbf{Benchmarks, statistics and data.} Benchmarks compare quantum kernels with tuned classical learners on the same classical data {[}37,39{]}. The framework of Lanes et al.~{[}8{]}, a preprint, asks that a claimed advantage be validated and exceed what classical computation attains; perspectives discuss the goals of quantum machine learning {[}69{]}, its opportunities, including quantum data {[}70{]}, and the properties an advantage should have {[}71{]}. Statistical practice supplies paired comparison of correlated AUCs {[}72{]}, false-discovery control, also under positive dependence {[}73,74{]}, detectable effects for a fixed test set {[}75,76{]}, resampling of splits {[}77{]}, preregistration with pre-existing data {[}78{]} and the REFORMS checklist {[}79{]}. An in silico imaging trial gave results consistent with those of a clinical comparison of mammography modalities {[}80{]}, and M-SYNTH supplies simulated mammograms over densities, lesions and doses {[}81,82{]}. Quantum models have been applied to clinical mammograms {[}83{]} and BreastMNIST {[}84{]}, for which a leakage-controlled benchmark design has been introduced {[}85{]}. The benchmark here uses the M-SYNTH patch set of {[}13{]} with a circuit-matched surrogate, learned surrogates and six tuned classical learners under a pre-specified protocol.

\textbf{Gap.} These results show that expressivity, entanglement and noise concentrate fidelity kernels, that bandwidth controls the effect, that at small bandwidth a fidelity kernel is Gaussian with a quantum-Fisher-information metric, and that tuned classical learners are strong comparators. For maps with 3-body phase terms they leave three questions open: the closed form of the metric and of the lower edge of the bandwidth window, where concentration sets in across qubit counts and bandwidths, and how such a kernel compares with a surrogate matched to its own circuit. Section 2 answers the first, and Section 4 reports the concentration map, the agreement of the measured window with the closed form, and the benchmark.

\hypertarget{contributions}{%
\subsection{1.2 Contributions}\label{contributions}}

\begin{itemize}
\tightlist
\item
  A family of hypergraph-phase fidelity kernels with singleton, pairwise and 3-body terms, with proofs that members with pairwise terms are non-stationary, that every stationary approximation carries an error bounded below by half the kernel's oscillation along difference classes, that 3-body terms contribute phase content outside the span of pairwise characters, that the mean kernel is bounded below by \(2^{-d}\) at every repetition count, \(d\) being the dimension of the binary span of the hyperedges, and that at one repetition the lower edge of the bandwidth window scales as \(1/\surd Q\), with \(Q\) the trace of the surrogate metric.
\item
  A closed-form 3-body surrogate, derived to second order in the bandwidth and verified against the exact kernel, whose metric weights explain how hyperedge order sets the kernel's length scale, with its counterpart at two repetitions.
\item
  Closed-form shot, readout-mitigation and extrapolation budgets for a single kernel entry, the invariance of the SVM under a common contraction of the Gram matrix, and the resulting bound on the error in the AUC.
\item
  A closed-form bandwidth, computed from the metric of the circuit and the covariance of the inputs, without labels and without kernel evaluations, with a measurement of how well the same metric predicts both edges of the bandwidth window over 48 combinations of circuit, inputs, repetition count and qubit count, and three tests with criteria fixed in advance of what it says about accuracy, on 32 classification tasks.
\item
  A pre-specified concentration map for the member with all pairs and all triples over 8 to 20 qubits, and a bandwidth scan at 8 qubits, which show that the registered bandwidth of \(2\pi\), the operating point of an earlier pairwise benchmark, lies far outside the window of this member at every qubit count.
\item
  A pre-specified benchmark at 8 qubits against the closed-form surrogate, learned surrogates and six classical learners, with an ablation of the pairwise and 3-body terms, on released code and data.
\end{itemize}

Propositions 3 and 4, the case \(d = n\) of Proposition 5 and the product-state case of Proposition 6 follow from published results {[}3--6,53,86{]}, Proposition 7 is a standard consequence of the SVM dual {[}14{]}, and the surrogate takes the general form of a Gaussian kernel weighted by the quantum Fisher information metric {[}10{]}; they are stated here for this family so that the argument is complete.

\hypertarget{theory}{%
\section{2. Theory}\label{theory}}

\hypertarget{the-kernel-family}{%
\subsection{2.1 The kernel family}\label{the-kernel-family}}

Fix a qubit count \(n\), a bandwidth \(\beta > 0\), a repetition count \(r \ge 1\) and a hypergraph on \(\{1, \dots, n\}\) whose hyperedges have at most three vertices, written as the disjoint union of the singletons \(V\), a set \(E\) of pairs and a set \(T\) of triples, with real coefficients \(c_{ijk}\) on \(T\) {[}46--48{]}. For an input \(x \in [0, 1]^{n}\) and a computational-basis sign vector \(z \in \{-1, +1\}^{n}\), the phase function is
\begin{equation}
\begin{split}\Phi(x;z) ={}& \sum \beta x_i z_i + \sum (\pi-\beta x_i)(\pi-\beta x_j)\,z_i z_j\\ &+ \sum c_{ijk}\,(\pi-\beta x_i)(\pi-\beta x_j)(\pi-\beta x_k)\,z_i z_j z_k,\end{split}
\tag{1}
\end{equation}
with the three sums over \(i \in V\), \((i, j) \in E\) and \((i, j, k) \in T\). With \(D(x)\) the diagonal unitary with entries \(\exp [i\Phi (x; z)]\) and \(H\) the Hadamard gate, the encoder and the fidelity kernel {[}1,42,44{]} are
\begin{equation}
|\psi(x)\rangle = \big[D(x)\,H^{\otimes n}\big]^{r}\,|0\rangle^{\otimes n},\qquad K(x,y) = |\langle\psi(y)|\psi(x)\rangle|^{2}.
\tag{2}
\end{equation}

Setting \(T = \emptyset\) with \(E\) the complete graph recovers the ZZ fidelity kernel with all-to-all entanglement {[}1,13{]}, and \(E = T = \emptyset\) gives a product-state kernel. We call these the pairwise member and the product-state member, and the member with all pairs, all triples and \(c = 1\) the designed member. Each hyperedge \(s\) carries a coefficient function \(\varphi_{s}(x)\), the factor multiplying the character \(\chi_{s}(z)\), the product of \(z_{i}\) over \(i \in s\) {[}16,53{]}. At \(r = 1\), \(K(x, y) = |2^{-n} \sum \exp [i \sum g_{s}(x, y) \chi_{s}(z)]|^{2}\), with the outer sum over \(z\) and \(g_{s}(x, y) = \varphi_{s}(x) - \varphi_{s}(y)\).

\hypertarget{properties}{%
\subsection{2.2 Properties}\label{properties}}

\textbf{Proposition 1 (non-stationarity).} Let \(r = 1\) and \(\beta > 0\). \(K\) depends on \((x, y)\) only through the phase differences \(g_{s}\), and \(K\) is a function of \(x - y\) alone if and only if every \(\varphi_{s}\) is affine, that is, if and only if \(E\) is empty and \(c_{ijk} = 0\) for every triple. In particular, \(K\) is non-stationary whenever \(E\) is non-empty.

\emph{Proof.} The first claim follows from the expression above, and if every \(\varphi_{s}\) is affine, every \(g_{s}\) is a linear function of \(x - y\). For the converse, let \(i\) be a vertex of a pair in \(E\) or of a triple with \(c_{ijk} \neq 0\), take a midpoint \(m\) in \([0, 1]^{n}\) with \(0 < m_{i} < 1\), and set \(x = m + (t/2)e_{i}\) and \(y = m - (t/2)e_{i}\), so that \(x - y = te_{i}\) for every such \(m\) and small \(t > 0\). Hyperedges that do not contain \(i\) give \(g_{s} = 0\). Each \(\varphi_{s}\) is affine in each coordinate separately, so for the others \(g_{s}\) is exactly \(t\) times the derivative of \(\varphi_{s}\) in \(x_{i}\) at \(m\): \(\beta\) for the singleton, \(-\beta (\pi - \beta m_{j})\) for a pair \((i, j)\) and \(-\beta c_{ijk}(\pi - \beta m_{j})(\pi - \beta m_{k})\) for a triple \((i, j, k)\). The phase difference is therefore \(tz_{i}\omega (z)\), where \(\omega\) collects these coefficients, each multiplied by the character of its hyperedge with \(i\) removed \((1, z_{j}\) or \(z_{j}z_{k})\), and does not depend on \(z_{i}\). Averaging over \(z_{i}\) gives \(K = [E \cos t\omega (z)]^{2}\), with the expectation over the other signs, and because these characters are orthonormal, \(K = 1 - t^{2}Q_{i}(m) + O(t^{4})\), where \(Q_{i}(m) = E \omega^{2}\) is the sum of the squared coefficients: \(\beta^{2}\) if \(i \in V\), \(\beta^{2}(\pi - \beta m_{j})^{2}\) for each pair \((i, j) \in E\) and \(\beta^{2}c_{ijk}^{2}(\pi - \beta m_{j})^{2}(\pi - \beta m_{k})^{2}\) for each triple \((i, j, k) \in T\). Let \(j\) share a pair or a triple with \(i\). As a function of \(m_{j}\), \(Q_{i}\) is a quadratic polynomial whose leading coefficient is \(\beta^{4}\) for the pair \((i, j)\), if present, plus \(\beta^{4}c_{ijk}^{2}(\pi - \beta m_{k})^{2}\) for each triple \((i, j, k)\); it is positive whenever \((i, j) \in E\), and otherwise whenever \(\beta m_{k} \neq \pi\) for one such triple. Two midpoints that differ only in \(m_{j}\) therefore give different values of \(Q_{i}\), and for small \(t\) the two input pairs, which have the same difference \(te_{i}\), give different values of \(K\). \(\blacksquare\)

\textbf{Proposition 2 (error of stationary approximations).} For a difference vector \(u\), let \(\operatorname{osc} (u)\) be the range of \(K\) over the input pairs with \(x - y = u\). For any stationary kernel \(\kappa\), \(\sup |K(x, y) - \kappa (x - y)| \ge \tfrac{1}{2} \sup \operatorname{osc} (u)\), with the suprema over all input pairs and over \(u\).

\emph{Proof.} On the pairs with \(x - y = u\) the approximation is the constant \(\kappa (u)\), and the supremum distance between a function and any constant is at least half the function's range. Taking the supremum over \(u\) gives the bound. \(\blacksquare\)

The bound holds for the whole class of stationary approximations {[}57--60{]} at once and can be estimated from samples of difference classes, which makes it a per-dataset measure of the kernel's non-stationary content.

\textbf{Proposition 3 (irreducible 3-body content).} If \(c_{ijk} \neq 0\) for some \((i, j, k) \in T\) and \(\varphi_{ijk}(x) \neq \varphi_{ijk}(y)\), the phase difference \(\Phi (x; \cdot) - \Phi (y; \cdot)\) has a non-zero coefficient on the degree-3 character \(\chi_{ijk}\) and equals no phase function supported on hyperedges of size two or less.

\emph{Proof.} The characters are orthonormal under the uniform measure on \(\{-1, +1\}^{n}\), so the expansion of a function in them is unique {[}53{]}, and the coefficient of \(\chi_{ijk}\) is \(c_{ijk}[\varphi_{ijk}(x) - \varphi_{ijk}(y)] \neq 0\). \(\blacksquare\)

Proposition 3 is a statement about the phase function. Characterising when the squared modulus in equation (2) carries the degree-3 content through to the kernel is an open theoretical question {[}49,52{]}.

\textbf{Proposition 4 (the bandwidth window).} (i) As \(\beta \to 0\), \(K \to 1\) and the Gram matrix tends to the all-ones matrix. (ii) As the ensemble of data-encoding unitaries approaches a unitary 2-design, kernel values between distinct inputs concentrate around \(2^{-n}\) {[}4{]}. An operating bandwidth must therefore lie strictly inside a window {[}5,6{]}, and the window must be measured.

\emph{Proof of (i).} At \(\beta = 0\) each pairwise coefficient equals \(\pi^{2}\) and each 3-body coefficient \(c_{ijk}\pi^{3}\), independently of \(x\), so \(\psi (x)\) is the same state for every input; continuity in \(\beta\) gives the limit. Part (ii) is the concentration result of ref. {[}4{]}. \(\blacksquare\)

\textbf{Proposition 5 (a floor at every repetition count).} Let \(B\) be the span over \(\mathrm{GF} (2)\) of the indicator vectors of the hyperedges with non-zero coefficients, \(d\) its dimension, and \(X\), \(Y\) independent and identically distributed inputs, with any distribution. For every \(\beta > 0\) and \(r \ge 1\),
\begin{equation}
\mathbb{E}\,K(X,Y) = \operatorname{Tr}\rho^{2} \ge 2^{-d},\qquad \rho = \mathbb{E}\,|\psi(X)\rangle\langle\psi(X)|.
\tag{3}
\end{equation}

When all singletons are present, \(d = n\) and the bound is the floor \(2^{-n}\) of section 3.2. This is the case for every member studied here, and the bound then reduces to the known lower bound, the inverse of the dimension, on the mean squared overlap of pure states {[}86{]}.

\emph{Proof.} \(K(x, y) = \operatorname{Tr} (\rho_{x}\rho_{y})\) with \(\rho_{x} = |\psi (x)\rangle \langle \psi (x)|\), so for independent and identically distributed inputs \(E K = \operatorname{Tr} \rho^{2}\) {[}3{]}. If \(\rho\) has \(k\) positive eigenvalues, which sum to one, the Cauchy--Schwarz inequality gives \(\operatorname{Tr} \rho^{2} \ge 1/k\) {[}86{]}. Index the computational basis by \(v \in \mathrm{GF} (2)^{n}\). The diagonal of \(D(x)\) depends on \(v\) only through the parities of \(v\) on the hyperedges, so it is constant on the cosets of the orthogonal complement of \(B\) {[}42,45{]}. The Hadamard transform exchanges functions supported on \(B\) with functions constant on those cosets, and multiplication by \(D(x)\) preserves both classes. Starting from the uniform vector \(H\otimes^{n}|0\rangle \otimes^{n}\), which is constant on the cosets, \(\psi (x)\) is therefore constant on the cosets after an odd number of layers and supported on \(B\) after an even number, so for each \(r\) it lies in one fixed subspace of dimension \(2^{d}\), whatever \(x\), and \(k \le 2^{d}\). For one layer between Hadamard gates this is the binary-code description of IQP circuits {[}42{]}: expanding each factor of \(D(x)\) as \(\exp (i\varphi_{s}\chi_{s}) = \cos \varphi_{s} + i \sin \varphi_{s} \chi_{s}\) shows that \(H\otimes^{n}D(x)H\otimes^{n}|0\rangle \otimes^{n}\) is supported on \(B\). \(\blacksquare\)

The bound concerns the mean over input pairs; individual kernel values can fall below it. It need not be attained: for one qubit at \(r = 2\) the mean kernel under uniform inputs tends to 5/8 as \(\beta\) grows, against 1/2 at \(r = 1\).

\textbf{Proposition 6 (the lower edge of the window at one repetition).} Let \(r = 1\) and \(c = 1\), let every singleton be present, and let \(X\) and \(Y\) be independent and identically distributed, with independent coordinates supported in {[}0, 1{]} and of common variance \(\sigma^{2} > 0\). Write \(\mu (\beta) = E K(X, Y)\), \(F = 2^{-n}\) and \(Q = \operatorname{tr} M = n + 2\pi^{2}|E| + 3\pi^{4}|T|\). As \(\beta \to 0\), \(1 - \mu = 2\beta^{2}\sigma^{2}Q[1 + O(\beta) + O(\beta^{2}Q)]\), so the first bandwidth \(\beta (\varepsilon)\) at which \(\mu\) falls to \(1 - \varepsilon\) satisfies \(\beta (\varepsilon) \sim [\varepsilon/(2\sigma^{2}Q)]^{1/2}\) as \(\varepsilon \to 0\). For \(n \ge 2\), the first bandwidth \(\beta *\) at which \(\mu\) falls to 2F satisfies \(\beta * \ge \min \{2\pi, [(n - 1)/(12Q)]^{1/2}/\sigma \}\). For uniform inputs, \(\sigma^{2} = 1/12\), these read \(\beta (\varepsilon) \sim (6\varepsilon/Q)^{1/2}\) and \(\beta * \ge [(n - 1)/Q]^{1/2}\).

\emph{Proof (outline; Appendix~A gives the full proof with explicit constants).} With \(\delta_{s} = \varphi_{s}(X) - \varphi_{s}(Y)\) and \(W = \sum \delta_{s}[\chi_{s}(z) - \chi_{s}(z')]\) for independent uniform sign vectors \(z\) and \(z'\), \(\mu = E \cos W\) and \(E W^{2} = 4 \sum \operatorname{Var} \varphi_{s}(X)\). For a hyperedge with \(k\) vertices, \(\operatorname{Var} \varphi_{s}(X) = k\pi^{2(k-1)}\beta^{2}\sigma^{2}[1 + O(\beta)]\), which gives the expansion; a fourth-moment bound for polynomials of degree at most three in the signs, the Bonami lemma {[}53{]}, controls the remainder. For the crossing, grouping sign pairs by the set \(J\) of coordinates on which they differ gives the exact identity \(\mu/F = \sum\) over \(J\) of \(\mathbb{E}_{z}\big|\mathbb{E}\exp\big(i\sum\varphi_{s}(X)[\chi_{s}(z)-\chi_{s}(z_{J})]\big)\big|^{2}\), with \(z_{J}\) the vector \(z\) with its signs in \(J\) flipped. Every term is non-negative, the empty set contributes 1, and the flip of one coordinate \(j\) contributes at least \(1 - 2 \sum E \delta_{s}^{2}\) over the hyperedges containing \(j\), so \(\mu/F \ge 1 + n - 12\beta^{2}\sigma^{2}Q\). \(\blacksquare\)

For nearest-neighbour pairs, all pairs, and all pairs with all triples, \(Q\) equals \(n + 2\pi^{2}(n - 1)\), \(n + \pi^{2}n(n - 1)\) and \(n + \pi^{2}n(n - 1) + \pi^{4}n(n - 1)(n - 2)/2\), so at fixed \(\varepsilon\) the lower edge scales as \(1/\surd n\), 1/n and \(1/(n\surd n)\) {[}6,11{]}. At \(r = 2\) the floor of Proposition 5 still holds, but the expansion takes the coefficient \(\operatorname{tr} M^{(2)}\) of section 2.3, and the crossing bound, which rests on the non-negative character expansion of the one-layer kernel, does not carry over. A sharp location of the upper edge for dense hypergraphs is open. The window of the designed member at \(r = 2\) is therefore measured (Sections 4.1 and 4.2), and Section 4.3 compares the measured edges with those of the surrogate.

\hypertarget{a-closed-form-surrogate-with-3-body-terms}{%
\subsection{2.3 A closed-form surrogate with 3-body terms}\label{a-closed-form-surrogate-with-3-body-terms}}

At \(r = 1\) and small phase differences, \(K(x, y) = 1 - \sum g_{s}^{2} + O(g^{3})\), because the characters are orthonormal and the phase difference has no constant component {[}10,53{]}. Linearising each \(g_{s}\) in \(u = x - y\) gives \(g_{i} = \beta u_{i}\), \(g_{ij} = -\pi \beta (u_{i} + u_{j}) + O(\beta^{2})\) and \(g_{ijk} = -c_{ijk}\pi^{2}\beta (u_{i} + u_{j} + u_{k}) + O(\beta^{2})\), so that \(\sum g_{s}^{2} = \beta^{2}u^{\mathsf{T}}Mu\) up to higher-order terms, with (for uniform \(c)\)
\begin{equation}
\begin{gathered}M = I + \pi^{2}Q_{2} + c^{2}\pi^{4}Q_{3},\\ Q_{2} = \sum (e_i+e_j)(e_i+e_j)^{\mathsf{T}},\qquad Q_{3} = \sum (e_i+e_j+e_k)(e_i+e_j+e_k)^{\mathsf{T}},\end{gathered}
\tag{4}
\end{equation}
where the sums run over \(E\) and \(T\), \(Q_{2}\) is the signless Laplacian of the graph \(E\) and \(Q_{3}\) its analogue for the 3-uniform hypergraph \(T\). The stationary kernel
\begin{equation}
\kappa(x,y) = \exp\!\big(-\beta^{2}\,u^{\mathsf{T}}Mu\big)
\tag{5}
\end{equation}
agrees with \(K\) to second order {[}10{]}, and for \(T = \emptyset\) it reduces to the closed-form surrogate of the ZZ map {[}11{]}. At \(r = 1\) the quantum Fisher information metric of the encoder is \(G(x) = 4 \sum \nabla \varphi_{s}(x)\nabla \varphi_{s}(x)^{\mathsf{T}}\), the sum over hyperedges, because the generators of the encoding are diagonal and their characters orthonormal; \(G = 4\beta^{2}M + O(\beta^{3})\), so equation (5) is the Gaussian kernel \(\exp (-u^{\mathsf{T}}Gu/4)\) of Haug et al.~{[}10{]} evaluated for this map at leading order, with the metric in closed form. At \(r = 1\), \(\beta = 0.002\) and \(n = 4\) with all pairs and triples, the median of \((1 - K)/(1 - \kappa)\) over 40 input pairs drawn uniformly from \([0, 1]^{4}\) differed from 1 by \(1.25\times10^{-3}\). The weights in equation (4) show how hyperedge order sets the length scale: per unit of bandwidth, a 3-body term enters the metric with weight \(c^{2}\pi^{4} \approx 97c^{2}\), against \(\pi^{2} \approx 9.9\) for a pair and 1 for a singleton, and a k-body term with weight \(c^{2}\pi^{2(k-1)}\). At fixed \(\beta\), adding triples contracts the kernel's length scale and raises the effective rank of the Gram matrix {[}6,36,40{]}.

\textbf{Two repetitions.} The expansion keeps its form at \(r = 2\) with a different metric. For a Pauli matrix \(P\) write \(A_{j}(P) = P_{j} - \pi \sum P_{j}P_{k} - c\pi^{2} \sum P_{j}P_{k}P_{l}\), with the sums over the pairs and triples containing \(j\), let \(w = H\otimes^{n}D_{0}H\otimes^{n}|0\rangle \otimes^{n}\) with \(D_{0}\) the phase layer at \(\beta = 0\), and let \(L_{j} = A_{j}(Z) + A_{j}(X)\). Differentiating the encoder at \(\beta = 0\) gives
\begin{equation}
\begin{gathered}1 - K(x,y) = \beta^{2}u^{\mathsf{T}}M^{(2)}u + O(\beta^{3}),\\ M^{(2)}_{jk} = \operatorname{Re}\langle w|L_jL_k|w\rangle - \langle w|L_j|w\rangle\langle w|L_k|w\rangle,\end{gathered}
\tag{6}
\end{equation}
the covariance matrix of the generators in \(w\) {[}11,87{]}. At \(r = 1\) the same construction with \(L_{j} = A_{j}(Z)\) and \(w = H\otimes^{n}|0\rangle \otimes^{n}\) returns \(M\) of equation (4). For the designed member at \(n = 8\), \(M = 1,521I + 594J\) and \(M^{(2)} = 5,459I + 11,352J\), with \(J\) the all-ones matrix (traces \(1.69\times10^{4}\) and \(1.34\times10^{5}\)), and equation (6) agrees with the exact kernel on 200 input pairs drawn uniformly from \([0, 1]^{8}\) to a relative error below \(4\times10^{-6}\) (bandwidths \(2.44\times10^{-6}\) and \(4.88\times10^{-6}\), combined by two-point Richardson extrapolation). At small bandwidth the second repetition therefore contracts the length scale by a factor of about 1.9 across the input directions and 3.9 along the all-ones direction. \(\kappa^{(2)}(x, y) = \exp (-\beta^{2}u^{\mathsf{T}}M^{(2)}u)\) is the second-order surrogate at \(r = 2\); the benchmark in section 4 uses \(\kappa\) with the metric \(M\).

\textbf{A closed-form bandwidth.} The metric also fixes a scale. For independent inputs \(X\) and \(Y\) with covariance matrix \(\Sigma\), the expected squared distance \(\mathbb{E}\,(X-Y)^{\mathsf{T}}M(X-Y)\) equals \(2\operatorname{tr}(M\Sigma)\), so the expected exponent of the surrogate is one at the bandwidth
\begin{equation}
\beta_{0} = \frac{1}{\sqrt{2\operatorname{tr}(M\Sigma)}},
\tag{7}
\end{equation}
with \(M^{(2)}\) in place of \(M\) at two repetitions. To second order the mean kernel satisfies \(1-\mathbb{E}\,K(X,Y) = (\beta/\beta_0)^2\), so the lower edge of Proposition 6 is \(\beta(\varepsilon) \sim \beta_0\sqrt{\varepsilon}\), and for independent coordinates of common variance \(\sigma^{2}\) the trace is \(\operatorname{tr}(M\Sigma) = \sigma^2 Q\). Equation (7) uses the circuit and the inputs only: no label is read and no kernel value is computed. It is the counterpart, for the metric of a circuit, of the rules that set the width of a classical Gaussian kernel from the typical distance between inputs {[}88{]}. Haug et al.~bound the encoding scale through the quantum Fisher information metric so that every kernel value stays above a chosen minimum {[}10{]}. Sections 4.3 and 4.4 measure where \(\beta_{0}\) lies with respect to the window and to the accuracy of the kernel.

\hypertarget{kernel-entries-and-the-auc-under-finite-shots}{%
\subsection{2.4 Kernel entries and the AUC under finite shots}\label{kernel-entries-and-the-auc-under-finite-shots}}

On hardware a kernel entry is the probability of the all-zero outcome after preparing \(\psi (x)\) and applying the inverse of the circuit for \(y\), so \(S\) shots give an unbiased estimate with variance \(K(1 - K)/S\) {[}4,61,62{]}. Under independent symmetric readout flips of probability \(q\) per qubit, the tensored inverse of the readout matrix {[}63,64{]} keeps the estimate unbiased and multiplies its single-shot second moment by at most \([(1 - q)/(1 - 2q)]^{2n}\), 1.39 at \(n = 8\) and \(q = 0.02\). Zero-noise extrapolation {[}65--68{]} from noise factors 1, 3 and 5, with \(S\) shots at each, combines the three estimates with weights \((a_{1}, a_{3}, a_{5}) = (15/8, -5/4, 3/8)\) for a quadratic fit and \((13/12, 1/3, -5/12)\) for a straight line, which multiply the variance by \(a_{1}^{2} + a_{3}^{2} + a_{5}^{2} = 167/32\) and 35/24. Under a global depolarising factor \(f\) per fold, the extrapolated entry has expectation \(F + R(f)(K - F)\), with \(F = 2^{-n}\) and \(R(f) = a_{1}f + a_{3}f^{3} + a_{5}f^{5}\), that is \((15f - 10f^{3} + 3f^{5})/8\) and \((13f + 4f^{3} - 5f^{5})/12\) for the two fits. The extrapolated entries resolve a spread \(\sigma_{K}\) of kernel values at one standard error when
\begin{equation}
S > \frac{a_1^{2}v_1 + a_3^{2}v_3 + a_5^{2}v_5}{R(f)^{2}\,\sigma_K^{2}},
\tag{8}
\end{equation}
where \(v_{\lambda}\) is the single-shot variance of the mitigated estimate at noise factor \(\lambda\).

\textbf{Proposition 7 (affine invariance of the SVM).} For a soft-margin SVM with an unpenalised intercept, replacing the training and test kernels \(K\) by \(fK + c_0\), with \(f > 0\) and \(c_0\) real, leaves the decision function unchanged if the box constraint \(C\) is replaced by \(C/f\).

\emph{Proof.} On the dual feasible set {[}14{]} the labels satisfy \(y^{\mathsf{T}}\alpha = 0\), so the constant \(c_{0}\) drops out of the objective and of every score. The substitution \(\alpha = f\tilde\alpha\) maps the dual for \((fK + c_0,\, C/f)\) onto the dual for \((K,\, C)\) and multiplies the objective by \(1/f\), so the maximisers correspond, the kernel part of every score is unchanged and the intercept conditions coincide. \(\blacksquare\)

Global depolarising noise {[}4,22,62{]} contracts every entry, the diagonal included, towards \(F\) by the common factor \(R(f)\), so it changes the classifier only through the shot noise. For the noise model of Hubregtsen et al.~{[}62{]}, with entries \(\eta_{i}\eta_{j}K_{ij} + (1 - \eta_{i}\eta_{j})F\) for survival probabilities \(\eta_{i}\), the same holds when all circuits share one \(\eta\): the entries are then \(\eta^{2}K + (1 - \eta^{2})F\), which by Proposition 7 leave the classifier unchanged once \(C\) is replaced by \(C/\eta^{2}\), so their per-entry correction matters only when the survival probabilities differ between circuits. If the resulting score errors are zero-mean Gaussian with the standard deviation of every positive-minus-negative score gap at most \(\tau\), the expected change in the AUC, the probability that a positive case is scored above a negative one {[}75{]}, is at most \(h\tau \surd (2/\pi) + o(\tau)\), where \(h\) is the density of the score gaps at zero, assumed bounded and continuous there (Appendix~B).

\hypertarget{methods}{%
\section{3. Methods}\label{methods}}

\hypertarget{data-and-representation}{%
\subsection{3.1 Data and representation}\label{data-and-representation}}

M-SYNTH {[}81,82{]} is a public in-silico mammography dataset built on the VICTRE in silico imaging pipeline {[}80{]}. We used 1,200 different phantoms, 150 lesion-present and 150 lesion-absent in each of four breast densities, half of each group at the lowest and half at the highest dose that the dataset offers for that density. The lesion is a spiculated mass of radius 5.0 mm. One \(256 \times 256\) patch was cut per phantom at the native pitch of 0.085 mm, centred on the lesion, and each lesion-absent patch takes the position of a lesion-present patch of the same density, dose and split part, so that position carries no information about the label. The patches hold the detector-linear (for-processing) signal; the distributed pixel value is the reciprocal of that signal and was converted back. The frozen splits are stratified on density, dose and label (training 672, validation 176 and test 352, each half lesion-present: 336, 88 and 176), and no phantom occurs in two parts. The patch set is shared with ref. {[}13{]}. No feature value was missing, and no patch was excluded. Each patch is described by 39 features: intensity statistics and percentiles, skewness and kurtosis, Laplacian and gradient statistics, difference-of-Gaussians responses at five scales, centre--surround contrasts and four spectral band energies; the code that computes them is in the code record (Section 6). Features were standardised and reduced to \(n\) principal components, both fitted on the training split, then mapped to {[}0, 1{]} with the training 1st and 99th percentiles and clipped. The retained variance was 0.943 at \(n = 8\) and 0.996 at \(n = 20\).

\hypertarget{pre-specified-protocol}{%
\subsection{3.2 Pre-specified protocol}\label{pre-specified-protocol}}

The operating point, the concentration criteria, the qubit-count rule, the comparators, the statistics and the decision rules were fixed in an internal protocol dated 27 October 2026, before any label was read {[}78{]}. An addendum approved on 3 December 2026 fixed values that the protocol left open and changed no threshold, bandwidth or circuit member. An amendment approved on 23 December 2026, before any model was trained on the patch set used here, fixed that patch set and changed nothing else in the analysis. The study was not registered in a public registry; the addendum and the amendment are in the code record (Section 6), and the protocol is available from the corresponding author on request. The designed member was evaluated at \(\beta = 2\pi\) and \(r = 2\), the operating point that validation had selected for the pairwise member in earlier versions of ref. {[}13{]}, on the patch set used before the amendment. On the patches used here validation selects \(\pi/8\) for that member, the smallest bandwidth compared there {[}13{]}.

On the training Gram matrix \((N = 672)\) we computed three criteria: R1, the mean off-diagonal entry divided by the floor \(2^{-n}\) {[}4{]}; R2, the effective rank divided by \(N\), with the effective rank defined as the exponential of the Shannon entropy of the normalised eigenvalues {[}40{]}; and R3, the mean training-by-test entry divided by \(2^{-n}\). A qubit count was admissible if R1 \(\ge 4\), R2 \(\le 0.50\) and R3 \(\ge 4\). The rule was applied to \(n = 8\), \ldots, 20 before labels were read. Classification endpoints were pre-specified at every admissible \(n\), and at the lower bound \(n = 8\) as non-confirmatory if no \(n\) was admissible. A bandwidth scan at \(n = 8\), with \(\beta \in \{\pi/8, \pi/4, \pi/2, \pi, 2\pi \}\) for the designed, pairwise and product-state members, was pre-specified as a diagnostic. Departures from the protocol were recorded in the addendum: the primary closed-form surrogate takes the published form, without the division of the exponent by 2n in the implementation that the protocol cites, which is evaluated as a secondary contrast (Section 3.4); the minimum detectable effect is computed for the realised test split, with the protocol's value also reported (Section 3.5); and a label-free pre-check of the concentration criteria was computed on 2 December 2026, on the earlier patch set and before the addendum was approved. In the run reported here the registered program computed the endpoints at \(n = 8\) and the scan of qubit counts separately, and the values at \(n = 20\) come from a second program (Section 3.3). No other deviation from the protocol, the addendum or the amendment was recorded.

\hypertarget{simulation}{%
\subsection{3.3 Simulation}\label{simulation}}

All kernels were computed by exact classical statevector simulation; no quantum hardware was used. Each state was obtained by evaluating the phase polynomial on all \(2^{n}\) basis states with a fast Walsh--Hadamard transform {[}89{]} and applying the \(r\) layers exactly, and Gram matrices were assembled in blocks with NumPy {[}90{]}. The implementation agreed with direct dense construction to \(8.6\times10^{-15}\) and reproduced the concentration values of the pairwise member at \(n = 8\) from the benchmark of ref. {[}13{]} (mean off-diagonal entry 0.0074, 1.90 times the floor) to within \(2\times10^{-15}\). A second program, written separately and with its own state simulation, gave the same criteria in every digit of Table 1 for 8 to 19 qubits, and the same test AUCs of the three members, of both closed-form surrogates and of the RBF-kernel SVM to within \(1\times10^{-15}\). The values at 20 qubits come from the second program alone, because the registered program was stopped there for computing time.

\hypertarget{comparators}{%
\subsection{3.4 Comparators}\label{comparators}}

\textbf{Closed-form surrogate.} Equation (5) with the designed member's \(E\) and \(T\) and \(c = 1\), used as a precomputed kernel. A second normalisation, with the exponent divided by 2n, was evaluated as a secondary contrast.

\textbf{Learned surrogates.} Two families were fitted to the training Gram matrix by minimising the squared Frobenius error with L-BFGS-B {[}91,92{]} and analytic gradients: cosine features \(\surd (2/D) \cos (Wx + b)\) {[}58{]} with learned \(W\), \(b\) and scale \((D = 64, 256\) and 1,024), and a one-hidden-layer tanh feature network (widths 64/32 and 256/64), all within a parameter cap equal to the number of distinct training Gram entries (226,128). Within each family the configuration with the lowest training-by-validation relative Frobenius error was selected, and the family with the lower error entered the primary contrast.

\textbf{Classical learners.} Random forest {[}93{]} (6 configurations), histogram gradient boosting {[}94{]} (6), Laplacian-kernel SVM (60), RBF-kernel SVM (60), k-nearest neighbours (5) and logistic regression (4), all on the same n-dimensional input, fitted with scikit-learn {[}95{]} and each selected on validation AUC; the learner with the highest validation AUC entered the primary contrast. Appendix~C lists the grids.

\textbf{Kernel classifiers.} For the quantum and surrogate kernels, a support-vector machine {[}14,95{]} with penalty \(C \in \{0.1, 1, 10, 100\}\) was selected on validation AUC, and the test split was scored once.

\hypertarget{statistics}{%
\subsection{3.5 Statistics}\label{statistics}}

Differences in test AUC were tested with the paired DeLong test {[}72{]} and adjusted by the Benjamini--Hochberg procedure {[}73{]} across the seven pre-specified contrasts at \(n = 8\): the kernel against the closed-form surrogate, the best learned surrogate and the best classical learner; the designed member against the pairwise and product-state members; the pairwise against the product-state member; and the selection audit. The contrasts share one test split, and the procedure controls the false discovery rate when their test statistics are positively regression dependent {[}74{]}. The minimum detectable effect (MDE), computed by the Hanley--McNeil method {[}75{]} for the realised test split with the protocol's planning values (AUC 0.85, correlation between paired AUC estimates 0.75, two-sided \(\alpha = 0.05\), power 0.80), was 0.0410 {[}76{]}, against 0.0406 stated in the protocol. At the test AUC of the best classical learner the same calculation gives 0.0275. Pre-specified secondary analyses were 20 paired bootstrap resamples of the training split {[}77{]}, with identical indices for every arm and scoring on the frozen test split; sensitivity at a matched specificity of 0.90; and a selection audit comparing the validation-selected \(C\) with the \(C\) that maximises test AUC. The resamples measure the variability due to the training split only; they are not confidence intervals for the test AUCs.

\hypertarget{window-law-and-closed-form-bandwidth-exploratory}{%
\subsection{3.6 Window law and closed-form bandwidth (exploratory)}\label{window-law-and-closed-form-bandwidth-exploratory}}

These analyses were added after the pre-specified run and are exploratory.

\textbf{Window law.} For the product-state member, nearest-neighbour pairs, all pairs, and all pairs with all triples, at \(r = 1\) and 2, we determined from the inputs alone the bandwidths at which the mean kernel of the exact Gram matrix falls to 0.9 (lower edge, \(\varepsilon = 0.1)\), at which its effective-rank fraction reaches 0.50 (rank edge) and at which its mean falls to four times the floor, by bracketing and root finding, and the same crossings of the closed-form surrogate with the metric of that member and repetition count. The 48 cases cover, at \(n = 8\), the training inputs of the raw patches, those of the processed patches of ref. {[}13{]} and uniform random inputs, and, for the raw patches, \(n = 4\), 6, 10 and 12 without the nearest-neighbour member.

\textbf{Closed-form bandwidth.} The accuracy of the kernel at multiples of \(\beta_{0}\) (equation (7)) was examined in five steps, in this order. (i) The scale was found on a bandwidth profile of the four members at \(n = 8\) and \(r = 2\): 23 bandwidths from \(\pi/1,024\) to \(2\pi\), scored by nested cross-validation on the 848 training and validation patches {[}96{]}; the test split is not used. (ii) It was checked on the architecture sweep of ref. {[}13{]}, computed earlier for another purpose: 336 configurations of an angle map and of ZZ maps on five graphs with one to three repetitions at seven bandwidths, on WDBC and on the raw and processed patches. (iii) First test: the rule \(\beta = \beta_{0}\) on ten classification tasks from scikit-learn {[}95{]} that had not been used before. The tasks are wine (class 1 against the others), diabetes (target above its median), handwritten digits 3 against 8, 4 against 9, 1 against 8 and even against odd, and four synthetic tasks: two moons and two circles with noise features, Gaussian quantiles in eight dimensions, and a clustered problem with 20 features. (iv) Second test: the rule \(\beta = \beta_{0}/2\), chosen from the result of the first test, on twelve public tables of the rdatasets collection {[}97{]}, six biomedical (breast biopsies, plasma proteins in Alzheimer's disease, cell images, recurrence after prostate surgery, death in liver cancer, survey mortality) and six others (concrete strength, house prices, private colleges, window glass, credit default, staff attrition). (v) Third test: a bandwidth tuned on one circuit is carried over to another circuit at the same multiple of \(\beta_{0}\), on ten further tables of the same collection (telephone churn, juice brand, baseball salary, labour participation, homelessness, house sales, car prices, bad loans, caravan insurance, meat fat). The statement of the third test was formed on the data of the first two. Each test has a written plan with its criteria, dated before any kernel was computed on its tasks, and every test is reported.

The three tests share one design. Inputs were prepared as in Section 3.1, with 146 to 600 cases. The four members at \(r = 1\) and 2 give eight circuits for each task. The AUC is the mean over five folds repeated twice, with \(C\) chosen on four inner folds, at 17 bandwidths from \(\beta_{0}/16\) to \(16\beta_{0}\). In the first two tests the loss at a bandwidth is the best of the 17 mean AUCs minus the AUC there; because the best of 17 noisy means is biased upwards, the loss is overestimated. Both plans asked for a loss of at most 0.02 in at least 90\% of the series of one circuit on one task, and the second also that restricting the search to bandwidths up to \(\beta_{0}\) cost at most 0.01 in at least 95\% of the series. In the third test the bandwidth is chosen on circuit A by its inner AUC, in each outer training fold, and applied to circuit \(B\) at the same multiple of \(\beta_{0}\); the cost is the outer AUC of \(B\) at the bandwidth chosen on \(B\) itself in the same way, minus its outer AUC at the bandwidth taken from A, averaged over the ten outer folds. The comparison carries over the bandwidth itself, read at the nearest value of the grid. The third plan asked for a cost of at most 0.02 in at least 90\% of the 560 ordered pairs of circuits, and for a difference between the two costs, averaged within each task, whose 95\% \(t\) interval over the ten tasks lies above zero.

\hypertarget{results}{%
\section{4. Results}\label{results}}

\hypertarget{concentration-across-qubit-count}{%
\subsection{4.1 Concentration across qubit count}\label{concentration-across-qubit-count}}

At \(\beta = 2\pi\) the designed member met none of the three criteria at any qubit count from 8 to 20 (Table 1, Fig. 1a,b). R1 and R3 stayed close to one, rising from 1.08 and 1.08 at \(n = 8\) to 1.66 and 1.54 at \(n = 20\), so the mean kernel value lies at its floor \(2^{-n}\) (Proposition 5) up to a factor below two. The effective-rank fraction R2 was 0.990 at \(n = 8\) and at least 0.999 from \(n = 10\) upwards: the Gram matrix is close to the identity {[}3{]}. Under the pre-specified rule no qubit count is admissible at this bandwidth, and the classification endpoints are reported at \(n = 8\) as non-confirmatory (Section 4.5).

\begin{figure}[!htbp]
\centering
\includegraphics[width=\linewidth,height=0.58\textheight,keepaspectratio]{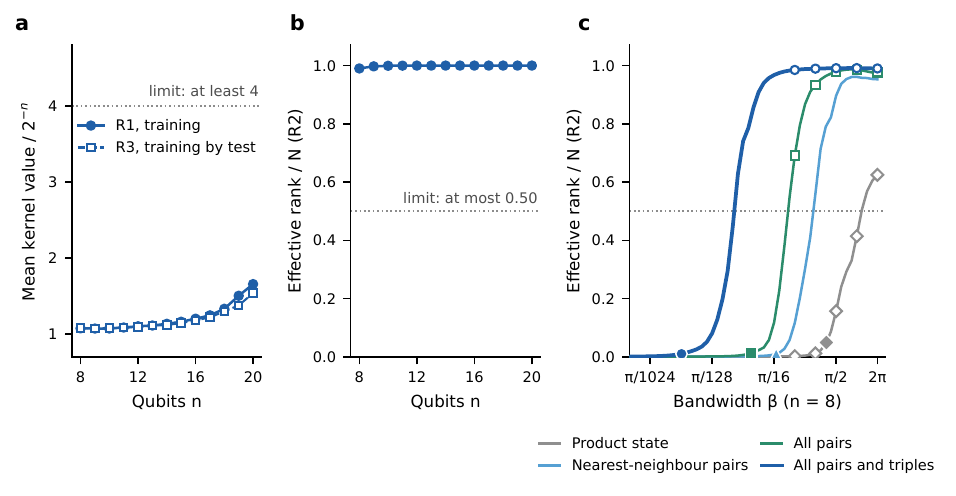}
\caption*{\textbf{Figure 1.} Concentration window of the hypergraph-phase kernels \((r = 2)\) on the training split \((N = 672)\). (a) Mean off-diagonal entry (R1) and mean training-by-test entry (R3) of the designed member relative to the floor \(2^{-n}\) at \(\beta = 2\pi\) for \(n = 8\text{--} 20\); dotted line, limit of 4. (b) Effective-rank fraction R2 of the designed member at \(\beta = 2\pi\); dotted line, limit of 0.50. (c) R2 at \(n = 8\) against the bandwidth for four members; open markers, the pre-specified scan of the product-state, pairwise and designed members; filled markers, the closed-form bandwidth \(\beta_{0}\) of equation (7) for each member.}
\end{figure}

\roomfor{11\baselineskip}

\textbf{Table 1.} Concentration criteria of the designed member at \(\beta = 2\pi\) on the training Gram matrix \((N = 672)\). Admissible: R1 \(\ge 4\), R2 \(\le 0.50\) and R3 \(\ge 4\). The values at 20 qubits come from the second program (Section 3.3).

{\footnotesize\setstretch{1.0}\setlength{\tabcolsep}{3.5pt}\begin{longtable}[]{@{}
  >{\raggedright\arraybackslash\hspace{0pt}}p{(\columnwidth - 10\tabcolsep) * \real{0.1739}}
  >{\raggedright\arraybackslash\hspace{0pt}}p{(\columnwidth - 10\tabcolsep) * \real{0.2174}}
  >{\raggedright\arraybackslash\hspace{0pt}}p{(\columnwidth - 10\tabcolsep) * \real{0.1196}}
  >{\raggedright\arraybackslash\hspace{0pt}}p{(\columnwidth - 10\tabcolsep) * \real{0.1522}}
  >{\raggedright\arraybackslash\hspace{0pt}}p{(\columnwidth - 10\tabcolsep) * \real{0.1196}}
  >{\raggedright\arraybackslash\hspace{0pt}}p{(\columnwidth - 10\tabcolsep) * \real{0.2174}}@{}}
\toprule\noalign{}
\begin{minipage}[b]{\linewidth}\raggedright\hspace{0pt}\ignorespaces 
Qubits \(n\)
\end{minipage} & \begin{minipage}[b]{\linewidth}\raggedright\hspace{0pt}\ignorespaces 
Retained variance
\end{minipage} & \begin{minipage}[b]{\linewidth}\raggedright\hspace{0pt}\ignorespaces 
R1
\end{minipage} & \begin{minipage}[b]{\linewidth}\raggedright\hspace{0pt}\ignorespaces 
R2
\end{minipage} & \begin{minipage}[b]{\linewidth}\raggedright\hspace{0pt}\ignorespaces 
R3
\end{minipage} & \begin{minipage}[b]{\linewidth}\raggedright\hspace{0pt}\ignorespaces 
Criteria met
\end{minipage} \\
\midrule\noalign{}
\endhead
\bottomrule\noalign{}
\endlastfoot
8 & 0.943 & 1.08 & 0.990 & 1.08 & none \\
9 & 0.952 & 1.07 & 0.997 & 1.07 & none \\
10 & 0.960 & 1.08 & 0.999 & 1.08 & none \\
11 & 0.968 & 1.09 & 1.000 & 1.09 & none \\
12 & 0.974 & 1.10 & 1.000 & 1.09 & none \\
13 & 0.979 & 1.11 & 1.000 & 1.11 & none \\
14 & 0.983 & 1.14 & 1.000 & 1.12 & none \\
15 & 0.987 & 1.16 & 1.000 & 1.15 & none \\
16 & 0.989 & 1.20 & 1.000 & 1.18 & none \\
17 & 0.992 & 1.25 & 1.000 & 1.22 & none \\
18 & 0.994 & 1.33 & 1.000 & 1.30 & none \\
19 & 0.995 & 1.51 & 1.000 & 1.38 & none \\
20 & 0.996 & 1.66 & 1.000 & 1.54 & none \\
\end{longtable}}

\hypertarget{the-bandwidth-window-at-8-qubits}{%
\subsection{4.2 The bandwidth window at 8 qubits}\label{the-bandwidth-window-at-8-qubits}}

The registered scan places the window by member (Fig. 1c). The designed member met no criterion at any of the five bandwidths: R1 was 1.03 to 1.38 and R2 0.985 to 0.991. The pairwise member had R1 = 9.75 at \(\beta = \pi/8\) but R2 = 0.691, and R2 = 0.934 to 0.986 at the larger values. The product-state member met all three criteria from \(\pi/8\) to \(\pi\) (R2 = 0.003, 0.013, 0.157 and 0.415) and left the window at \(2\pi\) (R2 = 0.625). At fixed bandwidth, each added order of interaction moves the Gram matrix towards the identity, as the metric weights in equation (4) indicate {[}10{]}.

Below the registered grid every member has a window. The effective-rank fraction reaches its bound of 0.50 at \(\beta = 1.17\pi\) for the product state, \(0.234\pi\) for nearest-neighbour pairs, \(0.100\pi\) for all pairs and \(0.0164\pi\), about \(\pi/61\), for all pairs with all triples. The registered bandwidth of \(2\pi\) is 122 times the upper edge of the designed member's window.

\hypertarget{the-closed-form-locates-the-window}{%
\subsection{4.3 The closed form locates the window}\label{the-closed-form-locates-the-window}}

The metric of the surrogate predicts both edges of the window without a simulation of the kernel (Table 2, Fig. 2). Over the 48 cases the bandwidth at which the exact mean kernel falls to 0.9 was 0.97 to 1.27 times the value \(\beta_0\sqrt{0.1}\) of the closed form (median 1.05). In the 36 cases with 8 to 12 qubits the rank criterion was always reached before the mean criterion, so it sets the upper edge, and the bandwidth at which the exact effective-rank fraction reaches 0.50 was 0.76 to 1.91 times the value of the surrogate (median 1.12), while these bandwidths themselves differ by a factor of 213. In units of \(\beta_{0}\) the upper edge lies between 1.7 and 7.0. At \(r = 1\) the lower edge falls with the qubit count, from 4 to 12, as \(n\) to the power \(-0.40\), \(-0.98\) and \(-1.63\) for the product state, all pairs, and all pairs with all triples; the closed form with the covariance of these inputs gives \(-0.40\), \(-0.98\) and \(-1.69\).

\begin{figure}[!htbp]
\centering
\includegraphics[width=\linewidth,height=0.58\textheight,keepaspectratio]{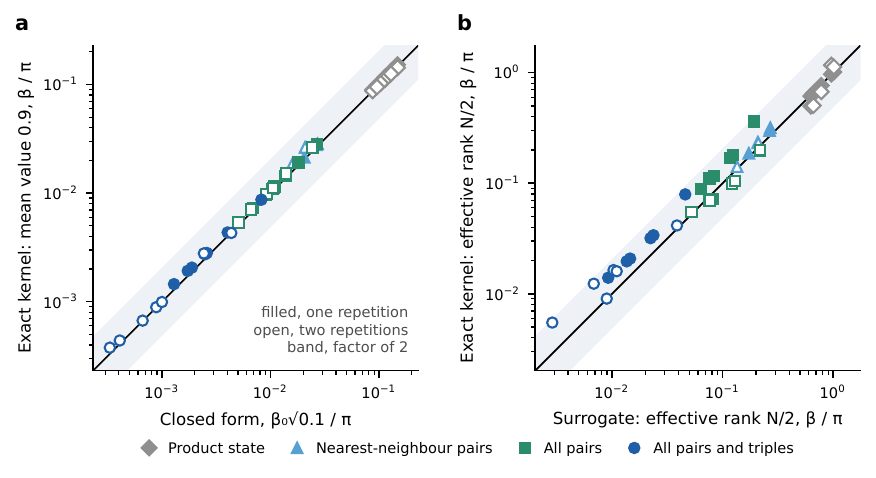}
\caption*{\textbf{Figure 2.} The closed form locates the bandwidth window (exploratory; 48 combinations of member, repetition count, inputs and qubit count). (a) Bandwidth at which the mean value of the exact kernel falls to 0.9, against the closed form \(\beta_0\sqrt{0.1}\). (b) Bandwidth at which the effective rank of the exact Gram matrix reaches N/2, against the same crossing of the closed-form surrogate, for the 40 combinations in which the exact kernel reaches it. Diagonal, equality; band, a factor of two; filled markers, \(r = 1\); open markers, \(r = 2\).}
\end{figure}

\roomfor{8\baselineskip}

\textbf{Table 2.} Closed-form and measured edges of the bandwidth window at \(n = 8\) on the training inputs of the raw patches \((N = 672)\). \(\operatorname{tr} M\), trace of the surrogate metric of that member and repetition count; \(\beta_{0}\), equation (7); lower edge, bandwidth at which the mean kernel falls to 0.9, with its ratio to \(\beta_0\sqrt{0.1}\); upper edge, bandwidth at which the effective-rank fraction reaches 0.50, for the exact kernel and for the surrogate, with their ratio.

{\scriptsize\setstretch{1.05}\setlength{\tabcolsep}{2.8pt}\begin{longtable}[]{@{}
  >{\raggedright\arraybackslash\hspace{0pt}}p{(\columnwidth - 16\tabcolsep) * \real{0.2303}}
  >{\raggedright\arraybackslash\hspace{0pt}}p{(\columnwidth - 16\tabcolsep) * \real{0.0393}}
  >{\raggedright\arraybackslash\hspace{0pt}}p{(\columnwidth - 16\tabcolsep) * \real{0.1011}}
  >{\raggedright\arraybackslash\hspace{0pt}}p{(\columnwidth - 16\tabcolsep) * \real{0.1124}}
  >{\raggedright\arraybackslash\hspace{0pt}}p{(\columnwidth - 16\tabcolsep) * \real{0.1292}}
  >{\raggedright\arraybackslash\hspace{0pt}}p{(\columnwidth - 16\tabcolsep) * \real{0.0787}}
  >{\raggedright\arraybackslash\hspace{0pt}}p{(\columnwidth - 16\tabcolsep) * \real{0.1011}}
  >{\raggedright\arraybackslash\hspace{0pt}}p{(\columnwidth - 16\tabcolsep) * \real{0.1292}}
  >{\raggedright\arraybackslash\hspace{0pt}}p{(\columnwidth - 16\tabcolsep) * \real{0.0787}}@{}}
\toprule\noalign{}
\begin{minipage}[b]{\linewidth}\raggedright\hspace{0pt}\ignorespaces 
Member
\end{minipage} & \begin{minipage}[b]{\linewidth}\raggedright\hspace{0pt}\ignorespaces 
\(r\)
\end{minipage} & \begin{minipage}[b]{\linewidth}\raggedright\hspace{0pt}\ignorespaces 
\(\operatorname{tr} M\)
\end{minipage} & \begin{minipage}[b]{\linewidth}\raggedright\hspace{0pt}\ignorespaces 
\(\beta_{0}\)
\end{minipage} & \begin{minipage}[b]{\linewidth}\raggedright\hspace{0pt}\ignorespaces 
Lower edge
\end{minipage} & \begin{minipage}[b]{\linewidth}\raggedright\hspace{0pt}\ignorespaces 
Ratio
\end{minipage} & \begin{minipage}[b]{\linewidth}\raggedright\hspace{0pt}\ignorespaces 
Upper edge, kernel
\end{minipage} & \begin{minipage}[b]{\linewidth}\raggedright\hspace{0pt}\ignorespaces 
Upper edge, surrogate
\end{minipage} & \begin{minipage}[b]{\linewidth}\raggedright\hspace{0pt}\ignorespaces 
Ratio
\end{minipage} \\
\midrule\noalign{}
\endhead
\bottomrule\noalign{}
\endlastfoot
Product state & 1 & 8 & \(0.361\pi\) & \(0.117\pi\) & 1.03 & \(0.967\pi\) & \(0.963\pi\) & 1.00 \\
Product state & 2 & 8 & \(0.361\pi\) & \(0.113\pi\) & 0.99 & \(1.17\pi\) & \(0.963\pi\) & 1.22 \\
Nearest-neighbour pairs & 1 & 146 & \(0.0857\pi\) & \(0.0284\pi\) & 1.05 & \(0.299\pi\) & \(0.266\pi\) & 1.13 \\
Nearest-neighbour pairs & 2 & 240 & \(0.0670\pi\) & \(0.0263\pi\) & 1.24 & \(0.234\pi\) & \(0.208\pi\) & 1.13 \\
All pairs & 1 & 561 & \(0.0431\pi\) & \(0.0144\pi\) & 1.06 & \(0.170\pi\) & \(0.117\pi\) & 1.45 \\
All pairs & 2 & 1,253 & \(0.0290\pi\) & \(0.00983\pi\) & 1.07 & \(0.0996\pi\) & \(0.121\pi\) & 0.82 \\
All pairs and triples & 1 & 16,925 & \(0.00786\pi\) & \(0.00273\pi\) & 1.10 & \(0.0318\pi\) & \(0.0223\pi\) & 1.43 \\
All pairs and triples & 2 & 134,495 & \(0.00280\pi\) & \(0.000890\pi\) & 1.01 & \(0.0164\pi\) & \(0.0103\pi\) & 1.59 \\
\end{longtable}}

The spread of the kernel values, which sets the number of shots needed to resolve them on a device (equation (8)), is largest near the same point: at \(r = 2\) its maximum lies at 0.76 to 1.32 times \(\beta_{0}\), and at \(\beta_{0}\) the spread is at least 81\% of that maximum for each of the four members. \(\beta_{0}\) thus marks a bandwidth at which the kernel is both inside its window and close to its largest measurable contrast.

\hypertarget{accuracy-in-units-of-the-closed-form-bandwidth}{%
\subsection{4.4 Accuracy in units of the closed-form bandwidth}\label{accuracy-in-units-of-the-closed-form-bandwidth}}

\textbf{Where the scale was found.} On the bandwidth profile of the four members {[}96{]} the accuracy stays within 0.01 of its maximum up to \(0.99\beta_{0}\) for all pairs with all triples, \(0.91\beta_{0}\) for all pairs, \(1.03\beta_{0}\) for nearest-neighbour pairs and \(1.17\beta_{0}\) for the product state, although the bandwidths themselves differ by a factor of 153. The architecture sweep of ref. {[}13{]} behaves in the same way (Fig. 3a). Each of its 96 configurations at or below \(\beta_{0}\) is within 0.008 AUC of the best bandwidth of the same circuit, on WDBC as on the raw and processed patches, while the median loss is 0.04 between \(2\beta_{0}\) and \(4\beta_{0}\) and 0.24 between \(8\beta_{0}\) and \(16\beta_{0}\).

\begin{figure}[!htbp]
\centering
\includegraphics[width=\linewidth,height=0.58\textheight,keepaspectratio]{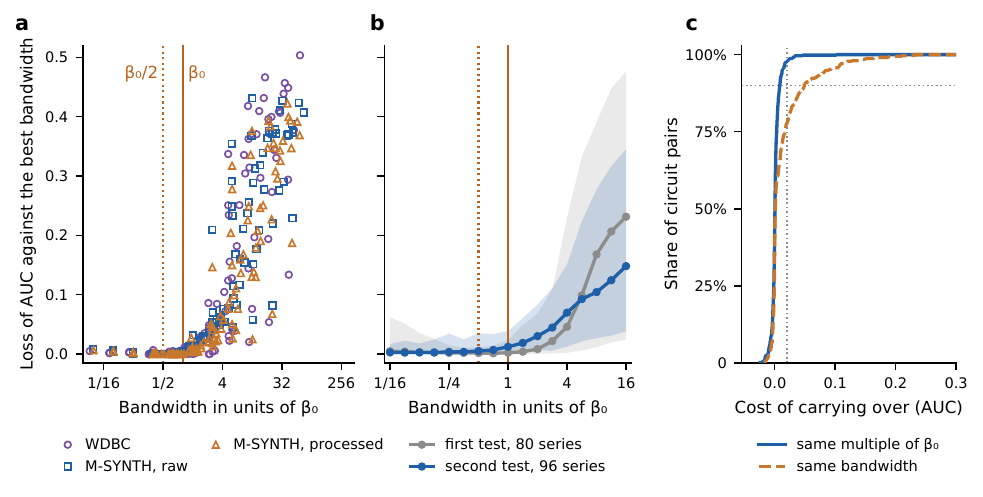}
\caption*{\textbf{Figure 3.} Accuracy against bandwidth in units of the closed-form bandwidth \(\beta_{0}\) (exploratory). (a) The 336 configurations of the architecture sweep of ref. {[}13{]}: loss of cross-validated AUC against the best bandwidth of the same circuit. (b) First and second test, each with four members at one and two repetitions: median and 10--90\% range of the loss over the series. Solid vertical line, \(\beta_{0}\), the rule of the first test; dotted vertical line, \(\beta_{0}/2\), the rule of the second test. (c) Third test: share of the 560 ordered pairs of circuits whose cost of carrying over a tuned bandwidth is at most the value on the horizontal axis, for the same multiple of \(\beta_{0}\) and for the same bandwidth; dotted lines, the criterion of the plan (a cost of 0.02 and a share of 90\%).}
\end{figure}

\textbf{First and second test: one multiple for every task.} Neither test met its criteria. The loss at \(\beta_{0}\) was at most 0.02 in 69 of 80 series (86\%; required, 90\%), with a median of 0.002 and a maximum of 0.061. The loss at \(\beta_{0}/2\), on the twelve tasks of the second test, was at most 0.02 in 79 of 96 series (82\%; required, 90\%), with a median of 0.005 and a maximum of 0.104 (Table 3, Fig. 3b). Restricting the search to bandwidths up to \(\beta_{0}\) cost at most 0.01 in 89 of 96 series (93\%; required, 95\%). The misses are concentrated on few tasks: two circles (8 of 8 series) and diabetes (3 of 8 series) at \(\beta_{0}\), and window glass (8 of 8 series), recurrence after prostate surgery (6 of 8 series) and survey mortality (3 of 8 series) at \(\beta_{0}/2\). On four of these tasks a smaller bandwidth is better. On window glass a larger one is, at 1.4 to 4.0 times \(\beta_{0}\), for all eight circuits. Among the choices without labels \(\beta_{0}/2\) is still the closest to the best bandwidth: over the 22 tasks its mean loss is 0.008, against 0.013 at \(\beta_{0}\), 0.044 at the largest bandwidth that meets the concentration criteria and 0.059 at one fixed bandwidth, \(\pi/8\), for all circuits; a bandwidth chosen with labels on the inner folds loses 0.007.

\roomfor{15\baselineskip}

\textbf{Table 3.} First and second test: loss of AUC against the best of 17 bandwidths, median over eight circuits (maximum). Best AUC, range over the circuits. With labels, bandwidth chosen on inner folds; window, largest bandwidth that meets the concentration criteria (R1 \(\ge 4\), R2 \(\le 0.50)\).

{\scriptsize\setstretch{1.05}\setlength{\tabcolsep}{2.8pt}\begin{longtable}[]{@{}
  >{\raggedright\arraybackslash\hspace{0pt}}p{(\columnwidth - 16\tabcolsep) * \real{0.0651}}
  >{\raggedright\arraybackslash\hspace{0pt}}p{(\columnwidth - 16\tabcolsep) * \real{0.1598}}
  >{\raggedright\arraybackslash\hspace{0pt}}p{(\columnwidth - 16\tabcolsep) * \real{0.0828}}
  >{\raggedright\arraybackslash\hspace{0pt}}p{(\columnwidth - 16\tabcolsep) * \real{0.1598}}
  >{\raggedright\arraybackslash\hspace{0pt}}p{(\columnwidth - 16\tabcolsep) * \real{0.1065}}
  >{\raggedright\arraybackslash\hspace{0pt}}p{(\columnwidth - 16\tabcolsep) * \real{0.1065}}
  >{\raggedright\arraybackslash\hspace{0pt}}p{(\columnwidth - 16\tabcolsep) * \real{0.1065}}
  >{\raggedright\arraybackslash\hspace{0pt}}p{(\columnwidth - 16\tabcolsep) * \real{0.1065}}
  >{\raggedright\arraybackslash\hspace{0pt}}p{(\columnwidth - 16\tabcolsep) * \real{0.1065}}@{}}
\toprule\noalign{}
\begin{minipage}[b]{\linewidth}\raggedright\hspace{0pt}\ignorespaces 
Test
\end{minipage} & \begin{minipage}[b]{\linewidth}\raggedright\hspace{0pt}\ignorespaces 
Task
\end{minipage} & \begin{minipage}[b]{\linewidth}\raggedright\hspace{0pt}\ignorespaces 
Cases
\end{minipage} & \begin{minipage}[b]{\linewidth}\raggedright\hspace{0pt}\ignorespaces 
Best AUC
\end{minipage} & \begin{minipage}[b]{\linewidth}\raggedright\hspace{0pt}\ignorespaces 
\(\beta_{0}/2\)
\end{minipage} & \begin{minipage}[b]{\linewidth}\raggedright\hspace{0pt}\ignorespaces 
\(\beta_{0}\)
\end{minipage} & \begin{minipage}[b]{\linewidth}\raggedright\hspace{0pt}\ignorespaces 
With labels
\end{minipage} & \begin{minipage}[b]{\linewidth}\raggedright\hspace{0pt}\ignorespaces 
Window
\end{minipage} & \begin{minipage}[b]{\linewidth}\raggedright\hspace{0pt}\ignorespaces 
\(\pi/8\)
\end{minipage} \\
\midrule\noalign{}
\endhead
\bottomrule\noalign{}
\endlastfoot
1 & Wine, class 1 & 178 & 0.996--1.000 & 0.002 (0.004) & 0.001 (0.007) & 0.002 (0.006) & 0.002 (0.013) & 0.008 (0.405) \\
1 & Diabetes & 442 & 0.833--0.840 & 0.003 (0.028) & 0.015 (0.061) & 0.003 (0.010) & 0.076 (0.117) & 0.053 (0.282) \\
1 & Digits 3 against 8 & 357 & 0.998--1.000 & 0.001 (0.002) & 0.000 (0.002) & 0.001 (0.002) & 0.003 (0.007) & 0.002 (0.349) \\
1 & Digits 4 against 9 & 361 & 1.000--1.000 & 0.000 (0.000) & 0.000 (0.001) & 0.000 (0.002) & 0.002 (0.007) & 0.001 (0.160) \\
1 & Digits 1 against 8 & 356 & 0.992--0.995 & 0.001 (0.003) & 0.001 (0.001) & 0.002 (0.003) & 0.004 (0.006) & 0.004 (0.302) \\
1 & Digits, even against odd & 600 & 0.978--0.984 & 0.003 (0.009) & 0.001 (0.005) & 0.003 (0.005) & 0.004 (0.075) & 0.006 (0.317) \\
1 & Two moons & 600 & 0.915--0.919 & 0.001 (0.007) & 0.008 (0.019) & 0.000 (0.002) & 0.043 (0.068) & 0.024 (0.356) \\
1 & Two circles & 600 & 0.795--0.846 & 0.008 (0.016) & 0.029 (0.041) & 0.003 (0.007) & 0.092 (0.155) & 0.075 (0.278) \\
1 & Gaussian quantiles & 600 & 0.942--0.992 & 0.000 (0.006) & 0.008 (0.019) & 0.001 (0.005) & 0.034 (0.179) & 0.026 (0.320) \\
1 & Clusters & 600 & 0.717--0.757 & 0.011 (0.027) & 0.005 (0.019) & 0.004 (0.016) & 0.039 (0.066) & 0.030 (0.222) \\
2 & Breast biopsies & 600 & 0.996--0.997 & 0.001 (0.001) & 0.002 (0.003) & 0.000 (0.001) & 0.036 (0.180) & 0.004 (0.053) \\
2 & Alzheimer's disease, plasma proteins & 333 & 0.845--0.851 & 0.005 (0.011) & 0.021 (0.035) & 0.007 (0.023) & 0.073 (0.131) & 0.052 (0.347) \\
2 & Cell images & 600 & 0.859--0.870 & 0.004 (0.006) & 0.003 (0.006) & 0.004 (0.009) & 0.036 (0.107) & 0.025 (0.316) \\
2 & Recurrence after prostate surgery & 288 & 0.745--0.792 & 0.027 (0.042) & 0.031 (0.051) & 0.011 (0.026) & 0.076 (0.105) & 0.041 (0.202) \\
2 & Death in liver cancer & 227 & 0.692--0.702 & 0.007 (0.010) & 0.014 (0.039) & 0.012 (0.051) & 0.047 (0.070) & 0.047 (0.194) \\
2 & Survey mortality & 600 & 0.846--0.851 & 0.011 (0.027) & 0.034 (0.047) & 0.002 (0.013) & 0.094 (0.153) & 0.062 (0.331) \\
2 & Concrete strength & 600 & 0.930--0.939 & 0.002 (0.004) & 0.003 (0.013) & 0.003 (0.007) & 0.033 (0.077) & 0.014 (0.128) \\
2 & House prices & 506 & 0.945--0.948 & 0.002 (0.004) & 0.008 (0.013) & 0.002 (0.008) & 0.027 (0.087) & 0.013 (0.209) \\
2 & Private colleges & 600 & 0.977--0.978 & 0.002 (0.002) & 0.004 (0.009) & 0.001 (0.003) & 0.021 (0.195) & 0.016 (0.434) \\
2 & Window glass & 146 & 0.814--0.860 & 0.061 (0.104) & 0.040 (0.055) & 0.032 (0.043) & 0.003 (0.018) & 0.057 (0.181) \\
2 & Credit default & 600 & 0.761--0.772 & 0.010 (0.019) & 0.020 (0.030) & 0.013 (0.025) & 0.075 (0.109) & 0.037 (0.203) \\
2 & Staff attrition & 600 & 0.675--0.694 & 0.009 (0.017) & 0.023 (0.043) & 0.035 (0.053) & 0.074 (0.111) & 0.069 (0.135) \\
\end{longtable}}

\textbf{Third test: carrying a tuned bandwidth over between circuits.} The best multiple of \(\beta_{0}\) depends on the task and little on the circuit. On the data of the first two tests one multiple per task, the same for the eight circuits, is within 0.02 of the best bandwidth of the circuit in 176 of 176 series, and one bandwidth per task in 159 of 176. The third test asked whether a bandwidth tuned on one circuit can therefore be carried over to another at the same multiple of \(\beta_{0}\). On the ten fresh tables the first criterion was met: the cost was at most 0.02 in 547 of 560 ordered pairs of circuits (98\%; required, 90\%), with a mean of 0.0012. When the bandwidth itself was carried over, the cost was at most 0.02 in 435 of 560 pairs (78\%), with a mean of 0.0152 (Table 4, Fig. 3c). The difference between the two costs, averaged within each task, was +0.0140 (95\% interval +0.0076 to +0.0203), so the second criterion was met as well. On the data of the first two tests, where the statement was formed, the cost was at most 0.02 in 93\% of 1,232 pairs at the same multiple and in 69\% at the same bandwidth. For a bandwidth tuned on the product state with one repetition, whose kernel is a product of \(n\) squared cosines, and used for all pairs with all triples at two repetitions, the conversion factor from the metric was 0.0075 to 0.0079 and the mean cost \(-0.0007\) (maximum over the tasks 0.003).

\roomfor{9\baselineskip}

\textbf{Table 4.} Third test: cost in AUC of carrying a tuned bandwidth from one circuit to another, 56 ordered pairs of eight circuits per task. Same multiple, bandwidth converted with \(\beta_{0}\) of each circuit; same bandwidth, no conversion; share, pairs with a cost of at most 0.02.

{\footnotesize\setstretch{1.0}\setlength{\tabcolsep}{3.5pt}\begin{longtable}[]{@{}
  >{\raggedright\arraybackslash\hspace{0pt}}p{(\columnwidth - 12\tabcolsep) * \real{0.2148}}
  >{\raggedright\arraybackslash\hspace{0pt}}p{(\columnwidth - 12\tabcolsep) * \real{0.0940}}
  >{\raggedright\arraybackslash\hspace{0pt}}p{(\columnwidth - 12\tabcolsep) * \real{0.1812}}
  >{\raggedright\arraybackslash\hspace{0pt}}p{(\columnwidth - 12\tabcolsep) * \real{0.1544}}
  >{\raggedright\arraybackslash\hspace{0pt}}p{(\columnwidth - 12\tabcolsep) * \real{0.0940}}
  >{\raggedright\arraybackslash\hspace{0pt}}p{(\columnwidth - 12\tabcolsep) * \real{0.1678}}
  >{\raggedright\arraybackslash\hspace{0pt}}p{(\columnwidth - 12\tabcolsep) * \real{0.0940}}@{}}
\toprule\noalign{}
\begin{minipage}[b]{\linewidth}\raggedright\hspace{0pt}\ignorespaces 
Task
\end{minipage} & \begin{minipage}[b]{\linewidth}\raggedright\hspace{0pt}\ignorespaces 
Cases
\end{minipage} & \begin{minipage}[b]{\linewidth}\raggedright\hspace{0pt}\ignorespaces 
Best AUC
\end{minipage} & \begin{minipage}[b]{\linewidth}\raggedright\hspace{0pt}\ignorespaces 
Same multiple: mean cost
\end{minipage} & \begin{minipage}[b]{\linewidth}\raggedright\hspace{0pt}\ignorespaces 
Share
\end{minipage} & \begin{minipage}[b]{\linewidth}\raggedright\hspace{0pt}\ignorespaces 
Same bandwidth: mean cost
\end{minipage} & \begin{minipage}[b]{\linewidth}\raggedright\hspace{0pt}\ignorespaces 
Share
\end{minipage} \\
\midrule\noalign{}
\endhead
\bottomrule\noalign{}
\endlastfoot
Telephone churn & 600 & 0.799--0.815 & 0.0052 & 86\% & 0.0411 & 59\% \\
Juice brand & 600 & 0.902--0.905 & 0.0002 & 100\% & 0.0086 & 82\% \\
Baseball salary & 263 & 0.870--0.913 & 0.0009 & 100\% & 0.0174 & 73\% \\
Labour participation & 600 & 0.763--0.772 & 0.0010 & 100\% & 0.0214 & 73\% \\
Homelessness & 452 & 0.650--0.665 & 0.0017 & 93\% & 0.0170 & 75\% \\
House sales & 600 & 0.960--0.961 & 0.0003 & 100\% & 0.0105 & 86\% \\
Car prices & 600 & 0.969--0.970 & \(-0.0004\) & 100\% & 0.0086 & 82\% \\
Bad loans & 600 & 0.742--0.755 & 0.0020 & 100\% & 0.0115 & 80\% \\
Caravan insurance & 600 & 0.696--0.700 & 0.0007 & 98\% & 0.0085 & 80\% \\
Meat fat & 215 & 0.996--0.998 & 0.0003 & 100\% & 0.0071 & 86\% \\
\end{longtable}}

On these ten tables one multiple per task is within 0.02 of the best bandwidth of the circuit in 80 of 80 series, and one bandwidth per task in 78 of 80. The loss at \(\beta_{0}/2\) was at most 0.02 in 80 of 80 series and at \(\beta_{0}\) in 75 of 80, and the search restricted to bandwidths up to \(\beta_{0}\) cost at most 0.01 in 80 of 80. The closed form therefore does not replace a search with labels. It supplies the unit of that search: one circuit of the family is tuned, and the metric converts the result for the others.

\hypertarget{the-pre-specified-benchmark-at-the-registered-bandwidth}{%
\subsection{4.5 The pre-specified benchmark at the registered bandwidth}\label{the-pre-specified-benchmark-at-the-registered-bandwidth}}

At \(n = 8\) and \(\beta = 2\pi\), 715 times \(\beta_{0}\) and far above its window, the designed kernel reached a test AUC of 0.488 (validation 0.570, \(C = 100)\), the level of chance (Table 5). The closed-form surrogate at the same bandwidth was level with it \((0.503; \Delta = -0.015\), \(p_{\mathrm{BH}}\) = 0.632), because at this bandwidth both Gram matrices are close to the identity. The six classical learners reached 0.898 to 0.934 on the same inputs, the RBF-kernel SVM selected on validation \(0.934\ (\Delta = -0.446\), \(p_{\mathrm{BH}}\) = \(1.4\times10^{-39}\)). The surrogate with the 2n-normalised exponent, which corresponds to a bandwidth four times smaller, reached 0.729. The representation therefore carries the class information, and the registered bandwidth hides it from the kernel.

The learned surrogates cannot reproduce a Gram matrix close to the identity: their relative Frobenius errors on the training matrix were 0.715 to 0.956 for the cosine family and 0.984 for both feature networks {[}57,60{]}. What they retain is a smooth kernel, and the feature network, selected by its error, reached 0.930. This contrast characterises the fitted surrogates rather than the kernel.

Across the 20 paired resamples of the training split the kernel averaged 0.498 (SD 0.027) against 0.927 (SD 0.005) for the RBF-kernel SVM and was ahead in 0 of 20. At a matched specificity of 0.90, sensitivity was 0.131 for the kernel and 0.841 for the RBF-kernel SVM. Choosing \(C\) on the test split instead of on validation would have changed the test AUC by +0.004.

\roomfor{11\baselineskip}

\textbf{Table 5.} Test AUC at \(n = 8\) and \(\beta = 2\pi\) on the frozen test split (352 patches, 176 lesion-present). \(\Delta\) is the designed kernel minus the arm; \(p\) from the paired DeLong test; \(p_{\mathrm{BH}}\) after Benjamini--Hochberg adjustment over the seven pre-specified contrasts. Rows without a contrast were not pre-specified for testing. All contrasts at \(n = 8\) are non-confirmatory under the pre-specified rule (Section 3.2).

{\footnotesize\setstretch{1.0}\setlength{\tabcolsep}{3.5pt}\begin{longtable}[]{@{}
  >{\raggedright\arraybackslash\hspace{0pt}}p{(\columnwidth - 10\tabcolsep) * \real{0.2786}}
  >{\raggedright\arraybackslash\hspace{0pt}}p{(\columnwidth - 10\tabcolsep) * \real{0.1786}}
  >{\raggedright\arraybackslash\hspace{0pt}}p{(\columnwidth - 10\tabcolsep) * \real{0.1000}}
  >{\raggedright\arraybackslash\hspace{0pt}}p{(\columnwidth - 10\tabcolsep) * \real{0.1143}}
  >{\raggedright\arraybackslash\hspace{0pt}}p{(\columnwidth - 10\tabcolsep) * \real{0.1643}}
  >{\raggedright\arraybackslash\hspace{0pt}}p{(\columnwidth - 10\tabcolsep) * \real{0.1643}}@{}}
\toprule\noalign{}
\begin{minipage}[b]{\linewidth}\raggedright\hspace{0pt}\ignorespaces 
Arm
\end{minipage} & \begin{minipage}[b]{\linewidth}\raggedright\hspace{0pt}\ignorespaces 
Validation AUC
\end{minipage} & \begin{minipage}[b]{\linewidth}\raggedright\hspace{0pt}\ignorespaces 
Test AUC
\end{minipage} & \begin{minipage}[b]{\linewidth}\raggedright\hspace{0pt}\ignorespaces 
\(\Delta\)
\end{minipage} & \begin{minipage}[b]{\linewidth}\raggedright\hspace{0pt}\ignorespaces 
\(p\)
\end{minipage} & \begin{minipage}[b]{\linewidth}\raggedright\hspace{0pt}\ignorespaces 
\(p_{\mathrm{BH}}\)
\end{minipage} \\
\midrule\noalign{}
\endhead
\bottomrule\noalign{}
\endlastfoot
Designed kernel (pairs and triples) & 0.570 & 0.488 & --- & --- & --- \\
RBF-kernel SVM (best classical) & 0.962 & 0.934 & \(-0.446\) & \(2.0\times10^{-40}\) & \(1.4\times10^{-39}\) \\
Learned surrogate, feature network & 0.954 & 0.930 & \(-0.442\) & \(2.6\times10^{-39}\) & \(9.0\times10^{-39}\) \\
Logistic regression & 0.958 & 0.929 & --- & --- & --- \\
Laplacian-kernel SVM & 0.960 & 0.925 & --- & --- & --- \\
Random forest & 0.935 & 0.913 & --- & --- & --- \\
Gradient boosting & 0.941 & 0.913 & --- & --- & --- \\
k-nearest neighbours & 0.947 & 0.898 & --- & --- & --- \\
Closed-form surrogate, 2n-normalised & 0.736 & 0.729 & \(-0.241\) & \(6.4\times10^{-9}\) & secondary \\
Learned surrogate, cosine features & 0.689 & 0.671 & \(-0.183\) & \(8.9\times10^{-6}\) & secondary \\
Product-state member (no entangling terms) & 0.591 & 0.620 & \(-0.131\) & 0.002 & 0.005 \\
Pairwise member (no 3-body terms) & 0.506 & 0.544 & \(-0.056\) & 0.194 & 0.271 \\
Closed-form 3-body surrogate & 0.500 & 0.503 & \(-0.015\) & 0.632 & 0.632 \\
\end{longtable}}

\hypertarget{ablation}{%
\subsection{4.6 Ablation}\label{ablation}}

At the registered bandwidth the members rank by their distance from the window. The product-state member, at 5.5 times its \(\beta_{0}\), reached 0.620, the pairwise member, at 69 times, 0.544, and the designed member, at 715 times, 0.488. The designed member was behind the product-state member by 0.131 (\(p_{\mathrm{BH}}\) = 0.005); the differences between the designed and the pairwise member \((-0.056\), \(p_{\mathrm{BH}}\) = 0.271) and between the pairwise and the product-state member \((-0.076\), \(p_{\mathrm{BH}}\) = 0.124) were not significant. An ablation at one common bandwidth thus measures the length scale of each member and not the content of its interaction terms, which has to be compared at bandwidths matched through equation (7), as in Fig. 3a.

\hypertarget{discussion}{%
\section{5. Discussion}\label{discussion}}

\hypertarget{a-design-rule-for-higher-order-feature-maps}{%
\subsection{5.1 A design rule for higher-order feature maps}\label{a-design-rule-for-higher-order-feature-maps}}

The scale of the bandwidth that suits a feature map is set by the metric of its circuit. Per unit of bandwidth a triple enters the metric with weight \(\pi^{4}\) against \(\pi^{2}\) for a pair (equation (4)), so the kernel's length scale contracts as hyperedge order grows, and the second repetition contracts it further: at \(n = 8\) and \(r = 2\) the trace of the metric is 8 for the product-state member, 240 for nearest-neighbour pairs, 1,253 for all pairs and \(1.34\times10^{5}\) for all pairs with all triples. The bandwidth \(\beta_{0}\) follows as the inverse square root and falls from \(0.36\pi\) to \(0.0028\pi\). A bandwidth taken over from a pairwise map therefore puts a map with 3-body terms outside its window, as the registered value of \(2\pi\) does here, and the remedy is a scale and not a change of circuit {[}5,6,98{]}.

Proposition 6 gives the same scale for the lower edge at one repetition: the bandwidth at which the mean kernel first falls to \(1 - \varepsilon\) is \(\beta_{0}\surd \varepsilon\), with a trace of order \(n\), \(n^{2}\) and \(n^{3}\) for nearest-neighbour pairs, all pairs, and all pairs with all triples. Its closest published counterparts are the \(n^{-1/2}\) scaling of the bandwidth for a product kernel {[}6{]} and the choice of the encoding scale from the quantum Fisher information metric {[}10{]}. The measurements of Section 4.3 extend it to two repetitions and to the upper edge, and those of Section 4.4 tie it to accuracy: the bandwidth that a task requires is not fixed by the circuit, but in units of \(\beta_{0}\) it is nearly the same for all circuits of the family. One search with labels, on the circuit that is cheapest to simulate, then serves the others through the metric, and the concentration criteria confirm that the converted point is inside the window {[}4,10,78{]}.

\hypertarget{the-closed-form-surrogate-as-a-design-instrument}{%
\subsection{5.2 The closed-form surrogate as a design instrument}\label{the-closed-form-surrogate-as-a-design-instrument}}

The surrogate costs one quadratic form per kernel entry {[}7,37{]} and serves three purposes. It locates the window (Section 4.3). It supplies the unit in which a bandwidth is tuned once and converted between circuits (Section 4.4). And it separates the stationary component of the kernel, which it captures at small bandwidth, from the non-stationary component, whose size Proposition 2 bounds from below for every stationary approximation and which only the exact kernel carries {[}20,60{]}. The second component grows as the bandwidth passes \(\beta_{0}\). A task on which the quantum kernel is to differ from a Gaussian kernel must therefore reward structure at that scale, which gives a concrete criterion for choosing data on which such a kernel is worth testing. The expansion extends directly to hyperedges of higher order {[}10,11{]}.

\hypertarget{relation-to-prior-work}{%
\subsection{5.3 Relation to prior work}\label{relation-to-prior-work}}

\textbf{The window and hyperedge order.} Bandwidth was known to move fidelity kernels between the all-ones limit and concentration {[}5,6{]}. For a product kernel the bandwidth that holds the mean kernel fixed falls as \(n^{-1/2}\), and for an IQP kernel with unshifted pair terms the bandwidth that held the top eigenvalue fixed fell as \(n^{-0.506}\) {[}6{]}; in that convention the leading metric is the identity whatever the entanglement {[}11{]}. Proposition 6 recovers the \(n^{-1/2}\) scaling for the product-state member and predicts faster contraction when pairs and triples enter at first order in the bandwidth, as in the convention used here. The measurements follow this ordering: the upper edge of the window at \(n = 8\) lies at \(1.17\pi\) for the product state, \(0.100\pi\) for all pairs and \(0.0164\pi\) for all pairs with all triples.

\textbf{The surrogate.} At small input scaling a fidelity kernel is a Gaussian kernel weighted by the quantum Fisher information metric {[}10{]}, and for the one-layer ZZ map this metric is \(I + \pi^{2}Q_{2}\) {[}11{]}. Equations (4) and (5) give the metric with 3-body terms and the surrogate in closed form: at \(r = 1\), \(\beta = 0.002\) and \(n = 4\) the median ratio \((1 - K)/(1 - \kappa)\) differed from 1 by \(1.25\times10^{-3}\), and at two repetitions equation (6) agreed with the exact kernel to a relative error below \(4\times10^{-6}\) on 200 random input pairs. For the ZZ map the bandwidth at which the quadratic form stops describing the kernel has been read off the fit {[}11{]}; equation (7) gives a scale of this kind from the metric itself. Bandwidth-tuned kernels are related to Gaussian and low-order polynomial kernels {[}7,37{]}, which is what the second-order surrogate predicts at and below \(\beta_{0}\).

\textbf{The benchmark.} Large benchmarks against tuned classical kernels on 58 datasets {[}39{]} and a leakage-controlled benchmark on medical-image features {[}85{]} have set the standard of comparison, and in such benchmarks the range of the feature scaling was the most important hyperparameter for classification {[}38{]} and an untuned bandwidth the main cause of poor accuracy {[}39{]}. The benchmark reported here is a controlled case of that effect: with circuit, inputs and classifier fixed, the bandwidth alone takes the designed member from chance at \(2\pi\), on the test split, to the level of the best classical learner when it is selected inside the window, in nested cross-validation on the other patches {[}96{]}.

\hypertarget{what-the-pre-specified-benchmark-decides}{%
\subsection{5.4 What the pre-specified benchmark decides}\label{what-the-pre-specified-benchmark-decides}}

The protocol transferred the operating point of a pairwise benchmark, selected on an earlier patch set {[}13{]}, to a map with 3-body terms. Its first rule, that no classification result counts as confirmatory unless the concentration criteria hold, worked as intended: it stopped the interpretation of the kernel's accuracy before labels were read, and the accuracy confirmed that decision. The comparator set follows the requirement of the framework of Lanes et al.~{[}8{]}, a preprint, that a claimed advantage be validated and exceed what classical computation attains, and the practice of benchmarks against tuned classical learners {[}9,38,39{]}. At this operating point the kernel does not reach the classical learners, and the reason is the bandwidth: the comparison of 3-body kernels with classical learners belongs inside the window. A pre-specified test of the designed member there is available as a separate record {[}96{]}. At \(\pi/64\), the largest value of a grid that is admissible, it reached a test AUC of 0.829 against 0.934 for the best classical learner; with the bandwidth selected on the training and validation patches, under equal budgets, it was level with the best classical model (0.942 against 0.944 in nested cross-validation). The exact statevector results also provide noise-free references for hardware executions of the same circuits {[}10,19{]}.

\hypertarget{limitations-and-future-work}{%
\subsection{5.5 Limitations and future work}\label{limitations-and-future-work}}

\begin{enumerate}
\def\labelenumi{\arabic{enumi}.}
\tightlist
\item
  \textbf{A pre-specified test inside the window.} The benchmark at \(2\pi\) is non-confirmatory by its own rule. The next test takes its bandwidth from inside the window, selected on the training data in units of \(\beta_{0}\), with the comparators and the decision rule unchanged, on data whose test split no arm has scored.
\item
  \textbf{Scope of the closed form.} The analyses of Sections 4.3 and 4.4 were added after the pre-specified run. The accuracy tests use eight qubits, inputs reduced to eight principal components and tasks of at most 600 cases, and the window was compared for 4 to 12 qubits. Larger circuits and hyperedges of higher order follow from the same expression and remain to be measured.
\item
  \textbf{Surrogates for concentrated kernels.} Learned surrogates initialised from the closed-form metric, or fitted with objectives that separate the diagonal from the off-diagonal structure, will make the learned-surrogate contrast informative for near-diagonal Gram matrices {[}55,56{]}.
\item
  \textbf{Clinical data and richer representations.} The benchmark uses one simulated dataset with a 39-feature representation; applying the same protocol to clinical mammography cohorts and to learned representations is the next validation step {[}80,83--85{]}.
\item
  \textbf{Hardware execution.} At \(n = 8\) and \(r = 2\) the designed member requires 560 two-qubit gates per state under a standard CX-ladder decomposition; with transpilation to native gate sets and measured device noise, equation (8) and Proposition 7 fix the shot budget at each window point and set the path to execution on near-term devices {[}4,27,99{]}.
\end{enumerate}

\hypertarget{data-and-code-availability}{%
\section{6. Data and code availability}\label{data-and-code-availability}}

The M-SYNTH dataset analysed in this study is publicly available {[}81{]} at \url{https://doi.org/10.57967/hf/2813} {[}82{]}. The simulation and analysis program with its self-test, the feature-extraction code, the feature table and frozen split files with SHA-256 digests, the addendum to the pre-specified protocol and the amendment that fixed the patch set, the run outputs (concentration scan with the source of every value, bandwidth scan, comparisons, learned-surrogate fits, paired resamples and run logs), the separately written second program with its outputs, the programs, written plans and complete outputs of the window law and of the three tests of the closed-form bandwidth, the script that computes the two-repetition metric of Section 2.3 with its outputs, a script that checks the propositions against exact simulation, the figure script and the manuscript generator are available from Zenodo at \url{https://doi.org/10.5281/zenodo.25575194}. Version 2 of the record holds the data and results reported here and replaces version 1, whose patches had been cut at wrong coordinates. The pre-specified protocol is available from the corresponding author on request. The public tables of Section 3.6 are distributed with scikit-learn {[}95{]} and rdatasets {[}97{]}, and the script that prepares them is in the record. The run used Python 3.10.12, NumPy 2.2.6 {[}90{]}, SciPy 1.15.3 {[}92{]}, scikit-learn 1.7.2 {[}95{]} and pandas 2.3.3. The analyses at 8 qubits took 148 s on one core. The scan with the registered program took 42 minutes for 8 to 19 qubits on two cores of a second computer (Python 3.13.18, NumPy 2.5.3, SciPy 1.18.1, scikit-learn 1.9.1).

\hypertarget{appendix-a-proof-of-proposition-6}{%
\section{Appendix~A: Proof of Proposition 6}\label{appendix-a-proof-of-proposition-6}}

Throughout, \(r = 1\), \(c = 1\) and every singleton is present; \(X\) and \(Y\) are independent and identically distributed, with independent coordinates \(X_i \in [0, 1]\) of means \(m_i\) and common variance \(\sigma^2 > 0\), so that \(\sigma^2 \le m_i(1-m_i) \le 1/4\). For a hyperedge \(s\) with \(|s|\) vertices write \(\nu_s = |s|\,\pi^{2(|s|-1)}\), so that \(Q = \sum_s \nu_s\) and \(\sum_s |s|\,\nu_s \le 3Q\).

\textbf{The mean kernel.} For any real function \(A\) of the signs, \(|\mathbb{E}_z e^{iA(z)}|^2 = \mathbb{E}\,e^{i[A(z)-A(z')]}\), with \(z\) and \(z'\) independent and uniform. With \(\delta_s = \varphi_s(X) - \varphi_s(Y)\), the expression for \(K\) at \(r = 1\) in Section 2.1 therefore gives
\begin{equation}\begin{gathered} \mu = \mathbb{E}\cos W,\qquad W = \sum_s \delta_s\,[\chi_s(z)-\chi_s(z')],\\ \mathbb{E}\,W^2 = 2\sum_s \mathbb{E}\,\delta_s^2 = 4\sum_s \operatorname{Var}\varphi_s(X),\end{gathered}\tag{A1}\end{equation}
where the sine part vanishes because exchanging \(z\) and \(z'\) changes the sign of \(W\), the second moment follows from \(\mathbb{E}\,[\chi_s(z)-\chi_s(z')][\chi_t(z)-\chi_t(z')] = 2\) for \(s = t\) and \(0\) otherwise, and the last equality holds because \(X\) and \(Y\) are identically distributed.

\textbf{Variances.} Let \(p_i = (\pi-\beta m_i)^2\). A singleton has \(\operatorname{Var}\varphi_s(X) = \beta^2\sigma^2 = \nu_s\beta^2\sigma^2\). For \(|s| \ge 2\), \(\varphi_s(X) = \prod_{i\in s}(\pi-\beta X_i)\) is a product of independent factors with \(\mathbb{E}(\pi-\beta X_i)^2 = p_i + \beta^2\sigma^2\), and telescoping the difference of the two products gives
\begin{equation}\operatorname{Var}\varphi_s(X) = \prod_{i\in s}(p_i+\beta^2\sigma^2) - \prod_{i\in s}p_i = \beta^2\sigma^2\sum_{i\in s}\,\prod_{j\in s,\,j<i}p_j\prod_{j\in s,\,j>i}(p_j+\beta^2\sigma^2).\tag{A2}\end{equation}

For \(0<\beta\le 2\pi\) every factor \(\pi-\beta X_j\) lies in \([-\pi,\pi]\), so \(p_j \le p_j + \beta^2\sigma^2 \le \pi^2\) and each of the \(|s|\) products in (A2) is at most \(\pi^{2(|s|-1)}\). For \(0<\beta\le\pi\), moreover, \(p_j \ge (\pi-\beta)^2\) and \(\beta^2\sigma^2 \le \beta^2/4\), so each product lies between \((\pi-\beta)^{2(|s|-1)}\) and \((\pi^2+\beta^2/4)^{|s|-1}\), and for \(|s| \le 3\) both bounds lie within a factor \(1 \pm 4\beta/\pi\) of \(\pi^{2(|s|-1)}\). Hence
\begin{equation}\begin{gathered}\operatorname{Var}\varphi_s(X) \le \nu_s\beta^2\sigma^2 \quad (0<\beta\le 2\pi),\\ \sum_s \operatorname{Var}\varphi_s(X) = \beta^2\sigma^2 Q\,\Big(1+\frac{4\theta_1\beta}{\pi}\Big),\quad |\theta_1|\le 1 \quad (0<\beta\le\pi).\end{gathered}\tag{A3}\end{equation}

\textbf{The expansion.} Since \(\cos w = 1 - w^2/2 + R(w)\) with \(0 \le R(w) \le w^4/24\), \(1-\mu = \mathbb{E}\,W^2/2 - \mathbb{E}\,R(W)\). For fixed \(X\) and \(Y\), \(W\) is a polynomial of degree at most three in the \(2n\) signs \((z, z')\), and the Bonami lemma {[}53{]} gives \(\mathbb{E}_{z,z'}W^4 \le 9^3(\mathbb{E}_{z,z'}W^2)^2 = 2916\,(\sum_s\delta_s^2)^2\). The same telescoping, with \(|\pi-\beta x_j| \le \pi\), gives \(|\delta_s| \le |s|\,\pi^{|s|-1}\beta\), so \(\sum_s\delta_s^2 \le \beta^2\sum_s|s|\,\nu_s \le 3\beta^2 Q\) and \(\mathbb{E}\,W^4 \le 8748\,\beta^2 Q\,\mathbb{E}\sum_s\delta_s^2 = 4374\,\beta^2Q\,\mathbb{E}\,W^2\). With (A1) and (A3), for \(0<\beta\le\pi\),
\begin{equation}1-\mu = 2\beta^2\sigma^2 Q\,\Big(1+\frac{4\theta_1\beta}{\pi}\Big)\Big(1-\frac{729}{2}\,\theta_2\,\beta^2 Q\Big),\qquad |\theta_1|\le 1,\quad 0\le\theta_2\le 1,\tag{A4}\end{equation}
which is the expansion of Proposition 6. Since \(\mu\) is continuous in \(\beta\) with \(\mu(0) = 1\), (A4) implies that for every \(\eta \in (0, 1)\) and every small enough \(\varepsilon\) the first bandwidth at which \(\mu = 1-\varepsilon\) lies between \([\varepsilon/(2(1+\eta)\sigma^2Q)]^{1/2}\) and \([\varepsilon/(2(1-\eta)\sigma^2Q)]^{1/2}\), so that \(\beta(\varepsilon) \sim [\varepsilon/(2\sigma^2Q)]^{1/2}\).

\textbf{The crossing.} Write \(z' = z_J\), with \(J\) the set of coordinates on which \(z'\) differs from \(z\); for independent uniform \(z\) and \(z'\), \(J\) is uniform over the \(2^n\) subsets of \(\{1,\dots,n\}\) and independent of \(z\). Because \(X\) and \(Y\) are independent and identically distributed, \(\mathbb{E}\,e^{i[a(X)-a(Y)]} = |\mathbb{E}\,e^{ia(X)}|^2\) for every real function \(a\), and with \(F = 2^{-n}\)
\begin{equation}\frac{\mu}{F} = \sum_{J}\mathbb{E}_z\Big|\mathbb{E}\exp\Big(i\sum_s\varphi_s(X)\,[\chi_s(z)-\chi_s(z_J)]\Big)\Big|^2 .\tag{A5}\end{equation}

Every term is non-negative and the empty set contributes 1. For \(J = \{j\}\), \(\chi_s(z) - \chi_s(z_J)\) equals \(2\chi_s(z)\) if \(j \in s\) and \(0\) otherwise, so the term is \(\mathbb{E}_z|\mathbb{E}\,e^{iA_j}|^2\) with \(A_j = 2\sum_{s\ni j}\varphi_s(X)\chi_s(z)\). For a real random variable \(A\), \(|\mathbb{E}\,e^{iA}| = |\mathbb{E}\,e^{i(A-\mathbb{E}A)}| \ge \mathbb{E}\cos(A-\mathbb{E}A) \ge 1 - \operatorname{Var}A/2\), so \(|\mathbb{E}\,e^{iA}|^2 \ge 1 - \operatorname{Var}A\) when \(\operatorname{Var}A < 2\), and trivially otherwise. By the orthonormality of the characters, \(\mathbb{E}_z\operatorname{Var}_X A_j = 4\sum_{s\ni j}\operatorname{Var}\varphi_s(X)\), and summing over \(j\) with (A3) gives, for \(0<\beta\le 2\pi\),
\begin{equation}\frac{\mu}{F} \ge 1 + n - 4\sum_s|s|\operatorname{Var}\varphi_s(X) \ge 1 + n - 4\beta^2\sigma^2\sum_s|s|\,\nu_s \ge 1 + n - 12\,\beta^2\sigma^2 Q.\tag{A6}\end{equation}

For \(n \ge 2\) the right-hand side exceeds 2 whenever \(\beta < [(n-1)/(12Q)]^{1/2}/\sigma\), so \(\mu > 2F\) for every \(\beta\) below \(\min\{2\pi, [(n-1)/(12Q)]^{1/2}/\sigma\}\), which is the bound on \(\beta^*\). \(\blacksquare\)

\hypertarget{appendix-b-the-bound-on-the-change-in-the-auc}{%
\section{Appendix~B: The bound on the change in the AUC}\label{appendix-b-the-bound-on-the-change-in-the-auc}}

Let \(\xi\) be the difference between the scores of a positive and a negative case drawn at random, computed with the exact kernel, and let \(h(\xi)\) be its density, assumed bounded and continuous at zero; the AUC is the probability that \(\xi > 0\) {[}75{]}. With shot noise the difference becomes \(\xi + e\), where, given the two cases, \(e\) is Gaussian with mean zero and standard deviation at most \(\tau\). The order of the two cases changes only if \(e\) has the opposite sign to \(\xi\) and \(|e| > |\xi|\), which has probability at most \(\Pr(Z > |\xi|/\tau)\) for a standard normal \(Z\), and the expected absolute change in the AUC is at most the probability that the order changes:
\begin{equation}\mathbb{E}\,|\Delta\mathrm{AUC}| \le \int_{-\infty}^{\infty}\Pr(Z>|\xi|/\tau)\,h(\xi)\,d\xi = \tau\int_{-\infty}^{\infty}\Pr(Z>|v|)\,h(\tau v)\,dv .\tag{B1}\end{equation}

As \(\tau \to 0\), \(h(\tau v) \to h(0)\) for every \(v\) and \(h\) is bounded, so by dominated convergence the right-hand side equals \(\tau h(0)\int\Pr(Z>|v|)\,dv + o(\tau) = h(0)\,\tau\sqrt{2/\pi} + o(\tau)\), because \(\int_0^\infty\Pr(Z>v)\,dv = \mathbb{E}\max(Z,0) = 1/\sqrt{2\pi}\). This is the bound of Section 2.4, with \(h = h(0)\). \(\blacksquare\)

\hypertarget{appendix-c-hyperparameter-grids}{%
\section{Appendix~C: Hyperparameter grids}\label{appendix-c-hyperparameter-grids}}

The grids are those of the analysis program in the code record (Section 6); the numbers of configurations were fixed in the protocol. Every configuration was fitted on the training split, the configuration with the highest validation AUC was selected, and the test split was scored once. The Laplacian and RBF kernels are \(\exp(-\gamma\|x-x'\|_1)\) and \(\exp(-\gamma\|x-x'\|_2^2)\) on the n-dimensional input. Random states and the initialisation seed of the learned surrogates were 0, and the learned surrogates were selected by the training-by-validation relative Frobenius error, which uses no labels (Section 3.4).

\textbf{Table C1.} Hyperparameter grids.

{\footnotesize\setstretch{1.0}\setlength{\tabcolsep}{3.5pt}\begin{longtable}[]{@{}
  >{\raggedright\arraybackslash\hspace{0pt}}p{(\columnwidth - 4\tabcolsep) * \real{0.1912}}
  >{\raggedright\arraybackslash\hspace{0pt}}p{(\columnwidth - 4\tabcolsep) * \real{0.6422}}
  >{\raggedright\arraybackslash\hspace{0pt}}p{(\columnwidth - 4\tabcolsep) * \real{0.1667}}@{}}
\toprule\noalign{}
\begin{minipage}[b]{\linewidth}\raggedright\hspace{0pt}\ignorespaces 
Learner
\end{minipage} & \begin{minipage}[b]{\linewidth}\raggedright\hspace{0pt}\ignorespaces 
Values searched
\end{minipage} & \begin{minipage}[b]{\linewidth}\raggedright\hspace{0pt}\ignorespaces 
Configurations
\end{minipage} \\
\midrule\noalign{}
\endhead
\bottomrule\noalign{}
\endlastfoot
Random forest & trees \(\in \{200, 500\}\), maximum depth \(\in \{6, 12\}\) or unlimited & 6 \\
Histogram gradient boosting & iterations \(\in \{100, 300\}\), learning rate \(\in \{0.03, 0.1, 0.3\}\) & 6 \\
Laplacian-kernel SVM & \(C \in \{0.1, 1, 10, 100\}\), \(\gamma \in \{0.01,\allowbreak 0.02,\allowbreak 0.05,\allowbreak 0.1,\allowbreak 0.2,\allowbreak 0.3,\allowbreak 0.5,\allowbreak 0.75,\allowbreak 1,\allowbreak 1.5,\allowbreak 2,\allowbreak 3,\allowbreak 5,\allowbreak 7.5,\allowbreak 10\}\) & 60 \\
RBF-kernel SVM & as the Laplacian-kernel SVM & 60 \\
k-nearest neighbours & \(k \in \{3, 5, 11, 21, 41\}\) & 5 \\
Logistic regression & \(C \in \{0.01, 0.1, 1, 10\}\), at most 4,000 iterations & 4 \\
SVM on the quantum and surrogate kernels & \(C \in \{0.1, 1, 10, 100\}\) & 4 \\
Learned surrogate, cosine features & \(D \in \{64, 256, 1,024\}\), L-BFGS-B with 1,000 iterations & 3 \\
Learned surrogate, feature network & widths 64/32 and 256/64, L-BFGS-B with 1,000 iterations & 2 \\
\end{longtable}}

\hypertarget{ethics}{%
\section{Ethics}\label{ethics}}

This study uses the public, simulated M-SYNTH dataset and public, de-identified tables distributed with scikit-learn and R packages (Section 3.6). The authors recruited no human subjects and collected no patient data, and no ethics approval was required.

\hypertarget{author-contributions}{%
\section{Author contributions}\label{author-contributions}}

A.T.: software, investigation, validation, writing -- review and editing. M.A.K.: formal analysis, methodology, writing -- review and editing. M.Y.E.H.: conceptualisation, methodology, supervision, writing -- original draft, writing -- review and editing.

\hypertarget{competing-interests}{%
\section{Competing interests}\label{competing-interests}}

A.T. and M.Y.E.H. are employees of Qanary Inc., a company developing mammography screening software, and M.A.K. is an intern at Qanary Inc.~M.Y.E.H. and A.T. are named inventors on a pending US patent application (no. 19/876,140) concerning input-integrity gating. The authors declare no other competing interests.

\hypertarget{acknowledgements}{%
\section{Acknowledgements}\label{acknowledgements}}

The authors thank the developers and maintainers of M-SYNTH and of the open-source scientific Python software used in this work.

\hypertarget{funding}{%
\section{Funding}\label{funding}}

This work was supported by Qanary Inc.~internal funds.

\hypertarget{declaration-of-ai-use}{%
\section{Declaration of AI use}\label{declaration-of-ai-use}}

LLM-based assistants (Claude, Anthropic) were used under the authors' supervision to draft and edit text, to write and check the patch preparation, analysis and figure code, to plan and run the exploratory analyses (Section 3.6), to check references and quoted numbers, and to prepare the submission files. A language-model assistant (Claude, Anthropic) was also used, under the authors' supervision, to search the literature, to resolve and check bibliographic records against Crossref, arXiv, PubMed, DataCite and OpenAlex, to draft the related-work subsection, the comparison with prior work and the added citations, and to complete the proofs of Propositions 1 and 6 and of the bound on the AUC and check them against exact simulation; the authors read the cited sources, checked the proofs, edited the text and approved every citation. All content was reviewed and approved by the authors, who take full responsibility for the manuscript.

\end{document}